%% file: draft.tex
\documentclass[lettersize,journal]{IEEEtran}
\usepackage{amsmath,amsfonts}
\usepackage{algorithmic}
\usepackage{algorithm}
\usepackage{array}
\usepackage{textcomp}
\usepackage{stfloats}
\usepackage{url}
\usepackage{verbatim}
\usepackage{graphicx}
\usepackage{cite}
\usepackage{graphicx}
\usepackage{xcolor}
\usepackage{psfrag}
\usepackage{pstool}
\usepackage{multirow}
\usepackage{multicol}
\usepackage{subfigure}
\usepackage{epstopdf}
\usepackage{balance}
\usepackage[normalem]{ulem}
\usepackage{etoolbox}
\usepackage[hidelinks]{hyperref}
\AtBeginEnvironment{thebibliography}{\fontsize{7pt}{9pt}\selectfont}
\IEEEoverridecommandlockouts
\IEEEpubidadjcol
\begin{document}

\title{{\color{black}Content-Aware Energy Modeling of\\ Hybrid Video Encoders}}
%\title{Modeling the Energy Demand for Hybrid Video Encoding / Content-aware Modeling of Energy Demand for Hybrid Video Encoding}
\author{\IEEEauthorblockN{Geetha Ramasubbu$^{\star}$, Andr\'e Kaup$^{\star}$, Christian Herglotz$^{\dagger}$}\\
\IEEEauthorblockA{$^{\star}$\textit{Multimedia Communications and Signal Processing,} 
\textit{Friedrich-Alexander University Erlangen-Nürnberg (FAU),}\\
$^{\star}$ Erlangen, Germany \\
$^{\star}$\{geetha.ramasubbu, andre.kaup\}@fau.de\\
}
\IEEEauthorblockA{{$^{\dagger}$\textit{Chair of Computer Engineering,}}
\textit{Brandenburgisch-Technische Universitat Cottbus-Senftenberg,}
Cottbus, Germany \\
$^{\dagger}$christian.herglotz@b-tu.de
}}

\markboth{Journal of \LaTeX\ Class Files,~Vol.~14, No.~8, January~2025}%
{Shell \MakeLowercase{\textit{et al.}}: A Sample Article Using IEEEtran.cls for IEEE Journals}

%\IEEEpubid{} 

\maketitle
%\vspace{-0.75cm}
\begingroup
\renewcommand{\thefootnote}{}
\footnotetext{\scriptsize
Copyright \copyright\ 2026 IEEE. Personal use of this material is permitted.
However, permission to use this material for any other purposes must be obtained
from the IEEE by sending an email to pubs-permissions@ieee.org.
Accepted for publication in IEEE Transactions on Circuits and Systems for Video Technology.
DOI: 10.1109/TCSVT.2026.3757202
}
\endgroup

\input{sections/abstract.tex}


\input{sections/introduction.tex}
\input{sections/literatureReview.tex}
\input{sections/expSetup.tex}
\input{sections/featureSpace.tex}
\input{sections/proposedModels.tex}
\input{sections/evalMethodology.tex}
\input{sections/evaluation.tex}
\input{sections/conclusion.tex}

\section*{Acknowledgment}
This work was funded by the Deutsche Forschungsgemeinschaft (DFG, German Research Foundation) – Project-ID 447638564.

\bibliographystyle{IEEEtran}
\bibliography{IEEEfull,literature}
\vspace{-0.5cm}
\input{sections/biography.tex}
\end{document}

%% file: sections/abstract.tex
\begin{abstract}
Analyzing the energy demand of video encoding is essential for designing energy-efficient compression algorithms, but extensive energy measurements require complex setups and are costly and time-consuming.
Hence, simple energy models are needed to estimate or predict encoding energy. 
Most existing models either rely on detailed encoder analysis or profiling with substantial computational overhead or provide lower accuracy, and their applicability across different encoder implementations has not been systematically investigated.
To address these limitations, this work presents a unified evaluation of encoding energy models across software encoders of AVC, HEVC, and VVC and proposes two energy prediction models. 
The first combines low-complexity encoding features with high-level encoding and sequence characteristics {\color{black}to form hybrid features, while the second applies budget-aware greedy feature selection over the combined hybrid and content feature space to obtain a compact subset for a content-aware model.}
The content-aware model predicts the measured encoding energy with mean absolute percentage errors of 8.20\%, 7.71\%, and 7.40\% for AVC, HEVC, and VVC, respectively. 
Its preset-specific computational complexity relative to the corresponding target encoding decreases from $+$37.61\% to $-$78.83\%, $+$60.08\% to $-$97.87\%, and $+$8.72\% to \mbox{$-$99.19\%}, respectively, from the fastest toward slower presets, where positive and negative values indicate computational costs above and below that of the target encoding, respectively.
%The content-aware model achieves average errors of {\color{black}8.20\%, 7.71\%, and 7.40\%} for AVC, HEVC, and VVC, respectively, with preset-specific computational complexity relative to encoding time decreasing from {\color{black}37.61\% to -78.83\%, 60.08\% to -97.87\%, and 8.72\% to -99.19\%}, respectively, from the fastest toward slower presets.
\end{abstract}
\vspace{-0.25cm}

%% file: sections/introduction.tex
\section{Introduction}\label{sec:intro}
\vspace{-0.10cm}
The rapid growth of Internet video traffic, driven by the widespread use of mobile devices, high-speed internet, and video-centric applications, has significantly increased the computational and energy requirements of video coding systems \cite{HuaweiReport}.
Modern codecs employ advanced coding tools to achieve high compression efficiency and coding gains, thereby increasing processing complexity \cite{VVCComplexity} and energy consumption of the encoding process. 
This trend presents challenges for battery-powered devices, where increased energy demand for video encoding can reduce their operational time \cite{Sharrab2013}, and for large-scale data centers, 
where software-based CPU encoding \cite{Herglotz2024} is a major contributor to global energy consumption and related CO$_2$ emissions \cite{HuaweiReport}.

The development of new video coding tools and standards further imposes greater demands on mobile and resource-constrained devices, such as smartphones, tablets, laptops, cameras, and embedded systems. 
These devices are required to support advanced codecs while meeting stringent power, memory, and thermal constraints. 
Therefore, analyzing and optimizing the energy demand of video encoders is essential in this context.
In this work, we focus on CPU-based software encoding, as software encoders typically represent the first practically available implementations of newly standardized video codecs. 
Optimized software encoders \cite{x264, x265, VVenC}, often derived from reference implementations \cite{JM, HM, VTM}, are released shortly after standardization and therefore play an important role in the early evaluation of a codec.

Unlike hardware implementations, software encoders enable comprehensive exploration of coding tools and operating conditions without fixed memory, power, or architectural constraints, thereby providing a suitable basis for analyzing compression and energy behavior across encoding configurations and content characteristics.
However, accurately measuring encoding energy requires dedicated, carefully controlled measurement setups that include specific power meters, repeated measurements, and statistical validation. 
As a result, exhaustive energy measurements are time-consuming, labor-intensive, and impractical during encoder development or algorithm design.

To address these challenges, several energy modeling approaches have been proposed.
However, compared with decoding energy modeling \cite{Li2012, Herglotz2018, Kraenzler2020}, only a limited number of studies explicitly address encoding energy.
Existing modeling approaches are often limited to specific coding configurations \cite{Rodriguez2015} or codecs \cite{Ramasubbu2022a, Ramasubbu2022b, Ramasubbu2024b, Eichermueller2024}.
Although some achieve high modeling accuracy, they require target encoding execution \cite{Ramasubbu2022a}, access to the encoded bit stream \cite{Ramasubbu2022b}, or detailed profiling \cite{Ramasubbu2024b}, thereby increasing computational overhead.

In contrast, lightweight modeling approaches based on the least-complex encoding preset avoid executing computationally expensive target presets \cite{Ramasubbu2022a,Ramasubbu2024b}, but either exhibit higher prediction errors or require profiling of the least-complex encoding preset.
These approaches therefore reveal a trade-off between modeling accuracy and computational complexity. 
Moreover, their applicability across software encoders of AVC, HEVC, and VVC has not been systematically investigated.
These limitations motivate the development of energy prediction models that improve accuracy while maintaining low computational overhead.
To this end, the main contributions of this work are summarized as follows:
\begin{itemize}
    \item We provide an overview and a critical discussion of existing encoding energy models, highlighting their underlying assumptions, modeling approaches, and practical limitations.
    {\color{black}\item We introduce lightweight energy models for encoding energy prediction, combining low-complexity encoding features with high-level encoding and sequence characteristics and further extending this representation with content features.
    \item We introduce a budget-aware greedy feature selection procedure to derive a compact feature subset for the content-aware energy prediction model while constraining the associated preprocessing overhead.
    \item We evaluate existing and proposed encoding energy models across software encoder implementations of AVC, HEVC, and VVC, demonstrating their applicability using the same model-specific feature representations, with separate models trained for each encoder and preset.}
    \item We present a detailed computational complexity analysis to assess the practical applicability of the models and investigate the trade-off between model accuracy and computational complexity.
\end{itemize}

The rest of this paper is structured as follows. 
Section~\ref{sec:litReview} reviews existing encoding energy models. 
Sections~\ref{sec:expsetup} and~\ref{sec:modelingFeatureSpace} describe the experimental setup and modeling feature space, respectively. 
Section~\ref{sec:proposedModel} presents the proposed energy models. 
{\color{black}Sections~\ref{sec:evalMethod} and~\ref{sec:eval} describe the evaluation methodology and present and discuss the evaluation results, respectively.} 
Finally, Section~\ref{sec:conclusion} concludes the paper.
\vspace{-0.20cm}

%% file: sections/literatureReview.tex
\section{Literature Review}\label{sec:litReview}
\vspace{-0.10cm}
{\color{black}In the literature, most research has focused on modeling \cite{Li2012, Herglotz2018, Kraenzler2020} and optimizing \cite{Herglotz2019, Kraenzler2022} the energy demand of video decoding, while comparatively few studies explicitly address the modeling of encoding energy, despite the higher computational complexity and energy demands of the encoding process.
The existing encoder energy modeling approaches can be distinguished into energy estimation and energy prediction models.
The energy estimation models rely on features obtained during or after encoding, whereas energy prediction models aim to determine energy consumption without executing the target encoding configuration, particularly when the target configuration is computationally expensive.}

Among the early works, \cite{Rodriguez2015} proposed a content-aware quantization-parameter (CAQP)-based {\color{black} energy prediction model}, where the encoding time is modeled as a function of the Quantization Parameter (QP) and Spatial Information (SI), and the resulting time estimate is used to derive the encoding energy using the relation between average power consumption and processing time. 
Despite its analytical simplicity, the CAQP model in \cite{Rodriguez2015} is limited to all-intra encoding and reports larger errors \cite{Rodriguez2015,Ramasubbu2024b}.
Subsequent work extended time-based energy modeling beyond QP-driven definitions by directly exploiting the empirical relationship between the encoder processing time and the energy consumption. 
For example, in \cite{Ramasubbu2022a}, a time-based (T) {\color{black} energy estimation model} was proposed, where the estimated encoding energy is expressed as a linear function of the measured encoder processing time, thereby improving estimation accuracy by accounting for encoding complexity. 

In addition, various feature-based encoding energy modeling approaches were explored. 
For example, \cite{Ramasubbu2022b} proposed a bit stream feature (BSF)-based {\color{black} energy estimation model} by applying the concept of feature-based decoding energy estimation to the encoding process. 
In this approach, the encoding energy of an HEVC-coded bit stream is estimated as a weighted sum of bit stream features, thereby enabling estimation of encoding energy based on the structural characteristics of the encoded bit stream. 
Similarly, the feature-based modeling concept was extended to low-level processor characteristics. For example, \cite{Ramasubbu2024b} proposed a processor event (PE)-based {\color{black} energy estimation model} that exploits the relationship between processor behavior during encoding and encoding energy consumption. 
In this model definition, the encoding energy is expressed as a weighted sum of processor events and learned model parameters, referred to as the processor event-specific energy, i.e., the energy required to execute that processor event.

According to \cite{Ramasubbu2024b}, the T model achieves an average error of 4.89\%, the BSF model reports an average error of 6.37\%, and the PE model achieves an average error of 5.37\%. 
However, all three approaches require execution of the target encoding configuration to obtain the necessary model features, such as encoding time, processor events, or features derived from the encoded bit stream, and thereby operate as estimators rather than predictors, restricting their applicability to post-encoding scenarios. 
Among them, the PE model is the most complex due to the profiling required to obtain the processor events, although it enables fine-grained investigation of function-specific energy demand \cite{Ramasubbu2024b} that is difficult to obtain from direct energy measurements.

To enable {\color{black} prediction of encoding energy}, \cite{Ramasubbu2022a,Ramasubbu2024b} leveraged the least-complex (LC) encoding preset as a lightweight preprocessing configuration. 
The underlying idea is that encoding at the LC preset incurs significantly lower computational cost while still exhibiting a strong correlation with the energy consumption of slower presets \cite{Ramasubbu2022a,Ramasubbu2024b}. 
Based on this observation, {\color{black} energy prediction models} were developed that use measurements obtained from the LC preset as predictors for more complex encoding configurations. 
To that end, \cite{Ramasubbu2022a,Ramasubbu2024b} introduced the least-complex time (LCT) and least-complex processor event (LCPE) models. 
According to \cite{Ramasubbu2024b}, the LCT model reports an average prediction error of 12.05\%, whereas the LCPE model achieves an average prediction error of 5.36\%. 
{\color{black}Unlike energy estimation models, both approaches enable energy prediction without executing the target encoding configuration. 
LCPE improves prediction accuracy over LCT at the cost of additional profiling of the LC encoding preset, whereas LCT requires only the LC encoding.}

{\color{black}More recently, content-aware modeling approaches have been explored for the prediction of encoding characteristics. For example, \cite{DeepVCA,Eichermueller2024a} employ video content information to predict bitrate.}
Similarly, \cite{Eichermueller2024} proposed a content-aware (CA) energy prediction model for SVT-AV1 that integrates encoder configuration parameters with spatial and temporal complexity descriptors to predict encoding energy.
This model achieved an average prediction error of 20.9\% for encoding energy when incorporating content features. 
Without content descriptors, the error increased to approximately 39\%, highlighting the significant influence of video content on encoding complexity and energy demand.

In summary, existing approaches reveal a clear trade-off between modeling overhead and model accuracy. 
{\color{black}The energy estimation models achieve relatively low estimation errors but require execution of the target encoding configuration, thereby incurring significant runtime or profiling overhead. 
The energy prediction models avoid executing the target encoding configuration but may require LC encoding, profiling, or content preprocessing and often exhibit higher prediction errors.}
The incorporation of content descriptors has improved prediction performance \cite{Eichermueller2024}, highlighting the strong influence of video content characteristics on encoding energy demand, but it may introduce additional feature-extraction overhead.

{\color{black}These findings, together with the limited research on low-complexity encoding energy prediction relative to the extensive work on decoding energy modeling, highlight the need for encoding energy models that improve prediction accuracy while maintaining low computational overhead.
This motivates the development of a content-aware energy prediction model that combines low-complexity encoding features with high-level encoding and sequence characteristics and content features.}

%% file: sections/expSetup.tex
\section{Experimental Setup}\label{sec:expsetup}
\vspace{-0.10cm}
In this work, we used 32 sequences from the JVET common test conditions \cite{CTC}, with varying sequence characteristics such as frame rate, resolution, and content type. 
These sequences are widely used in video codec evaluations \cite{Katsenou2022} because they encompass a broad range of spatial resolutions from 416$\times$240 to 3840$\times$2160, frame rates from 20 to 60 frames per second, and bit depths of 8 and 10 bits. 
This diversity of content in the video dataset enables a thorough evaluation of model performance across different sequence characteristics and operating conditions and ensures that the results apply to a wide range of real-world scenarios. 

Using this dataset, x264 (r3065)\cite{x264}, x265 (v4.0)\cite{x265}, and VVenC (v1.12) \cite{VVenC} were evaluated as representative encoder implementations of AVC, HEVC, and VVC standards, respectively. 
As VVenC is under active development, version 1.12, the latest stable release at the time of the experiments, was used.
The sequences were encoded using the supported presets of each encoder in a multi-core configuration. 
For x264 and x265, the quality levels were defined using the Constant Rate Factor (CRF), a widely used quality control mechanism \cite{Menon2023, Falahati2024}, with CRF values of 18, 23, 28, and 33 \cite{Menon2023}. 
As VVenC does not support CRF, fixed QP values of 22, 27, 32, and 37 were selected to approximate comparable quality levels.

To quantify the encoding energy, we used two consecutive measurements, following \cite{Ramasubbu2022a}:
\begin{equation}
E_{\mathrm{enc}} =
\int_{t_{0}}^{t_{0}+t_{\mathrm{enc}}} P_{\mathrm{total}}(t)\, dt 
- \int_{t_{0}}^{t_{0}+t_{\mathrm{enc}}} P_{\mathrm{idle}}(t)\ dt,
\end{equation}
{\color{black}where $t_0$ denotes the start time of the encoding process}, $t_{\mathrm{enc}}$ denotes the encoding duration, and $P_{\mathrm{total}}(t)$ and $P_{\mathrm{idle}}(t)$ represent the total and idle power consumption, respectively.
%The experiments are performed on a server-class workstation with an Intel Xeon W-1390 CPU (8 cores, 16 threads),  running CentOS~8. 
{\color{black}The experiments were performed on a server-class workstation running CentOS~8 and equipped with an Intel Xeon W-1390 CPU (8 cores, 16 threads) and 64 GB of RAM.}
The energy values are obtained using Intel’s Running Average Power Limit (RAPL) interface \cite{RAPLinAction2018}, which provides direct access to processor-level energy counters. 
{\color{black}As the energy values are obtained from the RAPL package energy counter, the reported energy corresponds to the CPU-package domain and does not include the separate DRAM RAPL domain.}
Each measurement is repeated multiple times \cite{Herglotz2025}. The encoding energy obtained from the $m$-th repetition is denoted as $E_{\mathrm{enc}}^{(m)}$. A confidence interval test is performed, as described in \cite{Bendat1971}, to ensure statistical significance and reduce the influence of noise and background processes.
Finally, the averaged encoding energy is obtained as:
\begin{equation}\label{avgEnc}
\bar{E}_{\mathrm{enc}} = \frac{1}{M} \sum_{m=1}^{M} E_{\mathrm{enc}}^{(m)},
\end{equation}
where $M$ denotes the number of repetitions, which is increased until the statistical confidence condition is satisfied.

The averaged encoding energy $\bar{E}_{\mathrm{enc}}$ serves as the target variable for the energy modeling approaches considered in this work. 
In general, the encoding energy is modeled as a function of a feature vector $\boldsymbol{n}_{\mathrm{set}}$, which varies across modeling approaches. 
Accordingly, the estimated encoding energy $\hat{E}_{\mathrm{enc}}$ is expressed as:
\begin{equation}
\hat{E}_{\mathrm{enc}} = g\!\left(\boldsymbol{n}_{\mathrm{set}}\right),
\end{equation}
where $g(\cdot)$ denotes the employed regression function. 
The feature vector $\boldsymbol{n}_{\mathrm{set}}$ represents a specific feature set, where the identifier $\mathrm{set}$ distinguishes between different model representations. 
The feature space, comprising all considered feature categories, is described in Section~\ref{sec:modelingFeatureSpace}, along with the model-specific feature sets for the approaches from the literature. 
The feature sets for the proposed models, as well as the employed regression framework, are described in Section~\ref{sec:proposedModel}.
\vspace{-0.10cm}

%% file: sections/featureSpace.tex
\section{Modeling Feature Space}\label{sec:modelingFeatureSpace}
\vspace{-0.10cm}
The modeling features are categorized based on their acquisition requirements and their role in describing the encoding process, as summarized in Table~\ref{tab:feature_categories}, 
which lists the feature categories, their representative features, corresponding notation, and the associated acquisition requirements.
As the first category of features, we consider encoding complexity features, including the encoding time $t_{\mathrm{enc}}$ and the processor events $\boldsymbol{n}_{\mathrm{pe}}$ observed during encoder execution. 
Encoding time $t_{\mathrm{enc}}$ is obtained after the encoding process and reflects the overall computational workload, corresponding to the wall-clock time of encoder execution. 
On the other hand, processor events $\boldsymbol{n}_{\mathrm{pe}}$, such as instruction counts, memory accesses, and cache activity, capture the underlying computational behavior during encoder execution. 
These processor events are obtained using the open-source profiling framework Valgrind and its Cachegrind component \cite{valgrind, callgrindPaper}. 
As profiling significantly slows down the original encoding process \cite{valgrind, callgrind2007}, it is performed separately, not alongside energy or encoding time measurements.

As the second category, we consider bit stream features $\boldsymbol{n}_{\mathrm{bsf}}$ derived from the encoded bit stream. 
They represent structural characteristics of the coded video \cite{Wien2014}. They are obtained by counting the occurrence of bit stream syntax elements associated with coding tools and processing stages, 
such as block sizes and syntax elements associated with intra- and inter-prediction, coefficient parsing and transformation in residual coding, and the use of in-loop filters.
These features are extracted by parsing the generated bit stream using analyzers \cite{JManalyzer,HManalyzer,VTManalyzer} based on the corresponding reference software frameworks (HM, VTM, JM) \cite{JM,HM,VTM}.

As the next category, we consider LC encoding complexity features, where encoding time $t_{\mathrm{LC,enc}}$ and processor events $\boldsymbol{n}_{\mathrm{lcpe}}$ are obtained for the LC encoding preset. 
{\color{black}Here, the LC encoding corresponds to the fastest considered preset of each encoder, namely \textit{ultrafast} for x264 and x265 and \textit{faster} for VVenC.}
In addition, as the next category, we consider the LC bitrate feature $b_{\mathrm{LC}}$, obtained from the LC encoding.
As the fifth category of features, we consider high-level encoding configuration features, such as the quality parameter $q$ (CRF or QP) and the encoding preset $p$. 
In addition, we consider high-level sequence features, including the spatial resolution $(w \cdot h)$, bit depth $d$, and number of frames $f$ of the input video sequence.

\input{texTables/featureCategories.tex}
As the final category, we consider content features, which capture spatial structure and texture, temporal dynamics, and motion characteristics of the video content, influencing encoder behavior, the resulting computational workload, and, consequently, the encoding energy.
{\color{black}The content features used in this work are summarized in Table~\ref{tab:content-features} and organized into four categories, each capturing a distinct aspect of the video content: luma-chroma, spatial, temporal, and spatio-temporal features.}

As the luma-chroma content feature category, we extract statistical descriptors of the luminance component $Y$ and saturation $S$. 
For each frame, $\mu(Y)$, $\sigma(Y)$, $\mathrm{var}(Y)$, and $\mu(S)$ are computed.
As the spatial content feature category, we extract texture features from the Gray Level Co-occurrence Matrix (GLCM) \cite{Haralick1973TexturalFF}, gradient-based features, and structural features using Histograms of Oriented Gradients (HoG) \cite{dalal2005histograms}. 
The following frame-level descriptors are computed: contrast $C_g$, homogeneity $H_g$, correlation $R_g$, energy $E_g$, and entropy $S_g$ from the GLCM; 
mean gradient magnitude $\mu(|\nabla Y|)$ and edge density $\rho(|\nabla Y|)$, where $\nabla Y$ denotes the spatial gradient of the luminance component $Y$ \cite{KatsenouTexture2017}; 
and the histogram of gradient orientations $h_g$, for which the mean $\mu(h_g)$ and standard deviation $\sigma(h_g)$ are used as sequence-level statistics.
\input{texTables/contentFeatures_full.tex}

As the temporal content feature category, we extract temporal features, including mean absolute difference (MAD), sum of absolute differences (SAD), optical flow-based motion features, and motion estimation (ME) error features, capturing average temporal intensity variation, accumulated temporal change, higher-order motion characteristics, and motion estimation accuracy, respectively.
The following frame-level descriptors are computed: $\mu(|Y_t - Y_{t-1}|)$ and $\sum |Y_t - Y_{t-1}|$, where $Y_t$ and $Y_{t-1}$ denote the luminance components of consecutive frames; 
$\mu(|\mathbf{v}|)$, $\mu(v_x)$, and $\mu(v_y)$, where $\mathbf{v} = (v_x, v_y)$ denotes the optical flow vector; and motion estimation error $e_{\mathrm{me}}$.

As the spatio-temporal content feature category, we extract Spatial Information (SI) and Temporal Information (TI), as defined in ITU-T Recommendation P.910 \cite{ITU2021}, 
as well as the spatial complexity feature $E$ and temporal complexity feature $h$ from the Video Complexity Analyzer (VCA) \cite{Menon2022}. 
These features capture spatial characteristics through SI and $E$, and temporal characteristics through TI and $h$. 
For each frame, $SI$, $TI$, $E$, and $h$ are computed. 

The frame-level descriptors are aggregated across the sequence to obtain sequence-level statistical representations.
The aggregation operator $\Phi\{\cdot\}$ denotes the set of statistical measures
\[
\Phi\{\cdot\} \in \{\mu,\sigma,\min,\max,p_{10},p_{50},p_{90}\},
\]
corresponding to the mean, standard deviation, minimum, maximum, and selected percentiles. 
{\color{black}The complete content feature set comprises 109 sequence-level statistics of the frame-level descriptors, as shown in Table~\ref{tab:content-features}.}
The feature categories in Table~\ref{tab:feature_categories} define the feature space used in this work for encoding energy modeling. 
Based on this feature space, different modeling approaches employ specific feature sets $\boldsymbol{n}_{\mathrm{set}}$, 
corresponding to subsets or combinations of the defined feature categories, which are described in the following sections.
\vspace{-0.10cm}

%% file: texTables/featureCategories.tex
\begin{table}[t]
\caption{Overview of the modeling feature space, including feature categories, representative features, notation, and acquisition requirements.}
\label{tab:feature_categories}
\centering
%\small
\fontsize{8.5pt}{10pt}\selectfont
\vspace{-0.30cm}
\setlength{\tabcolsep}{3pt}
\renewcommand{\arraystretch}{1.15}

\begin{tabular}{|l|l|l|l|}
\hline
\begin{tabular}[c]{@{}l@{}}\textbf{Feature}\\\textbf{category}\end{tabular} 
& \textbf{Feature names} 
& \textbf{Notation} 
& \begin{tabular}[c]{@{}l@{}}\textbf{Feature}\\\textbf{acquisition}\end{tabular} \\ \hline

\begin{tabular}[c]{@{}l@{}}Encoding\\complexity\end{tabular}
& \begin{tabular}[c]{@{}l@{}}Encoding time\\Processor events\end{tabular}
& \begin{tabular}[c]{@{}l@{}}$t_{\mathrm{enc}}$\\$\boldsymbol{n}_{\mathrm{pe}}$\end{tabular}
& \begin{tabular}[c]{@{}l@{}}Encoding\\execution\end{tabular} \\ \hline

Bit stream
& \begin{tabular}[c]{@{}l@{}}Bit stream syntax\\ elements\end{tabular}
& $\boldsymbol{n}_{\mathrm{bsf}}$
& \begin{tabular}[c]{@{}l@{}}Encoding\\+ preprocessing\end{tabular} \\ \hline

\begin{tabular}[c]{@{}l@{}}LC encoding\\complexity\end{tabular}
& \begin{tabular}[c]{@{}l@{}}LC encoding time\\LC processor events\end{tabular}
& \begin{tabular}[c]{@{}l@{}}$t_{\mathrm{LC,enc}}$\\$\boldsymbol{n}_{\mathrm{lcpe}}$\end{tabular}
& \begin{tabular}[c]{@{}l@{}}LC encoding\\execution\end{tabular} \\ \hline

\begin{tabular}[c]{@{}l@{}}LC encoding\\rate\end{tabular}
& LC bitrate
& $b_{\mathrm{LC}}$
& \begin{tabular}[c]{@{}l@{}}LC encoding\\execution\end{tabular} \\ \hline

\begin{tabular}[c]{@{}l@{}}High-level\\encoding config.\end{tabular}
& \begin{tabular}[c]{@{}l@{}}QP/CRF\\preset\end{tabular}
& \begin{tabular}[c]{@{}l@{}}$q$\\$p$\end{tabular}
& None \\ \hline

\begin{tabular}[c]{@{}l@{}}High-level\\sequence\end{tabular}
& \begin{tabular}[c]{@{}l@{}}Resolution\\bit depth\\number of frames\end{tabular}
& \begin{tabular}[c]{@{}l@{}}$w \cdot h$\\$d$\\$f$\end{tabular}
& None \\ \hline

Content
& See Table~\ref{tab:content-features}
& $\boldsymbol{n}_{\mathrm{content}}$
& Preprocessing \\ \hline

\end{tabular}
\vspace{-0.30cm}
\end{table}

%% file: texTables/contentFeatures_full.tex
\begin{table*}[h]
\centering
%\small
\fontsize{8.5pt}{10pt}\selectfont
%\caption{Frame-level content descriptors and corresponding sequence-level statistical representations used in the proposed content-aware hybrid feature model. Sequence-level features are obtained by applying statistical operators $\Phi\{\cdot\}\in\{\mu,\sigma,\min,\max,p_{10},p_{50},p_{90}\}$ to the corresponding frame-level descriptors.}
\caption{Frame-level content descriptors and corresponding sequence-level statistics used in the proposed content-aware model.}
\vspace{-0.20cm}
\setlength{\tabcolsep}{4.5pt}
\label{tab:content-features}
\begin{tabular}{|l|l|l|l|r|}
\hline
\textbf{\begin{tabular}[c]{@{}l@{}}Content \\ category\end{tabular}} 
& \textbf{Feature name} 
& \textbf{Frame-level descriptor} 
& \textbf{\begin{tabular}[c]{@{}l@{}}Sequence-level\\ statistics\end{tabular}} 
& \textbf{\# Content features} \\ \hline

\multirow{1}{*}{Luma \& Chroma}
& Luma statistics; mean saturation
& $\mu(Y),\; \sigma(Y),\; \mathrm{var}(Y),\; \mu(S)$
& $\Phi\{\cdot\}$
& 28 \\ \hline

\multirow{4}{*}{Spatial}
& GLCM
& $C_g,\; R_g,\; E_g,\; H_g,\; S_g$
& $\mu,\; \sigma$
& 10 \\ \cline{2-5}

& Edge density; texture gradient
& $\rho(|\nabla Y|),\; \mu(|\nabla Y|)$
& $\Phi\{\cdot\}$
& 14 \\ \cline{2-5}

& Gradient histogram
& $h_g(b),\; b=1\dots8$
& bins
& 8 \\ \cline{2-5}

& HoG statistics
& $h_g$
& $\mu,\; \sigma$
& 2 \\ \hline

\multirow{4}{*}{Temporal}
& MAD; SAD
& $\mu(|Y_t-Y_{t-1}|),\; \sum |Y_t-Y_{t-1}|$
& $\Phi\{\cdot\}$
& 14 \\ \cline{2-5}

& Optical flow histogram
& $h_v(b),\; b=1\dots5$
& bins
& 5 \\ \cline{2-5}

& Optical flow statistics
& $\mu(|\mathbf{v}|),\; \mu(v_x),\; \mu(v_y)$
& $\Phi\{\cdot\}$
& 21 \\ \cline{2-5}

& ME error
& $e_{\mathrm{me}}$
& $\mu$
& 1 \\ \hline

\multirow{2}{*}{Spatio-temporal}
& SITI
& $SI,\; TI$
& $\mu,\; \max$
& 4 \\ \cline{2-5}

& VCA
& $E,\; h$
& $\mu$
& 2 \\ \hline

\multicolumn{4}{|c|}{\textbf{Total number of content features}} 
& \textbf{109} \\ \hline

\end{tabular}
\vspace{-0.30cm}
\end{table*}

%% file: sections/proposedModels.tex
\section{Proposed Encoding Energy Modeling Approach}\label{sec:proposedModel}
This section presents the proposed models for {\color{black} encoding energy prediction}. The proposed models are constructed by progressively extending the feature set, 
starting from the encoding time of the LC preset, $t_{\mathrm{LC,enc}}$,  
and incorporating various features from the categories defined in Section~\ref{sec:modelingFeatureSpace}.
To train the energy models, Gaussian Process Regression (GPR) is employed as an alternative to linear regression (LR), as described in Section~\ref{subsec:gpr}.

\subsection{Proposed Models}\label{subsec:proposedModel}
As a baseline, we consider the LCT model proposed in \cite{Ramasubbu2022a}, where the encoding energy is modeled as a function of the encoding time measured at the LC preset. 
Using the general modeling definition introduced in Section~\ref{sec:expsetup}, this model can be expressed as:
\begin{equation}\label{lct}
\hat{E}_{\mathrm{enc}} = g\!\left(t_{\mathrm{LC,enc}}\right).
\end{equation}
{\color{black}We extend \eqref{lct} beyond its single-feature representation by incorporating additional features from the defined feature categories in Section~\ref{sec:modelingFeatureSpace}, namely the LC bitrate $b_{\mathrm{LC}}$, the quality parameter $q$, the number of frames $f$, the spatial resolution $w \cdot h$, and the bit depth $d$.}
The resulting feature set is denoted by $\boldsymbol{n}_{\mathrm{hf}}$ and is defined as:
\begin{equation}\label{hffeatues}
\boldsymbol{n}_{\mathrm{hf}} =
\left[
t_{\mathrm{LC,enc}},\;
b_{\mathrm{LC}},\;
q,\;
f,\;
w \cdot h,\;
d
\right].
\end{equation}

Using the general modeling definition introduced in Section~\ref{sec:expsetup}, the encoding energy is expressed as:
\begin{equation}\label{proposed1}
\hat{E}_{\mathrm{enc}} = g\!\left(\boldsymbol{n}_{\mathrm{hf}}\right).
\end{equation}

The resulting model \eqref{proposed1} is referred to as the Hybrid Feature (HF) model, reflecting the use of features from multiple feature categories.
We further extend the feature set $\boldsymbol{n}_{\mathrm{hf}}$ by incorporating the content features defined in Section~\ref{sec:modelingFeatureSpace}.
The resulting feature set is denoted by $\boldsymbol{n}_{\mathrm{cahf}}$ and is defined as:
\begin{equation}\label{cahffeatues}
\boldsymbol{n}_{\mathrm{cahf}} =
\left[
\boldsymbol{n}_{\mathrm{hf}},\;
\boldsymbol{n}_{\mathrm{content}}
\right],
\end{equation}
where $\boldsymbol{n}_{\mathrm{content}}$ denotes the set of content features summarized in Table~\ref{tab:content-features}.
{\color{black}The feature set $\boldsymbol{n}_{\mathrm{cahf}}$ represents the complete candidate feature set for the content-aware model.
A compact subset of $\boldsymbol{n}_{\mathrm{cahf}}$, denoted by $\boldsymbol{n}_{\mathrm{cahf}}^{*}$, is subsequently determined using the feature selection procedure described in Section~\ref{subsec:fs}.
Using the selected feature set, the encoding energy is expressed as:
\begin{equation}\label{proposed2}
\hat{E}_{\mathrm{enc}} =
g\!\left(\boldsymbol{n}_{\mathrm{cahf}}^{*}\right).
\end{equation}
The resulting model \eqref{proposed2} is referred to as the Content-Aware Hybrid Feature (CAHF) model.}

\subsection{Gaussian Process Regression for Energy Modeling}\label{subsec:gpr}
In the literature \cite{Herglotz2018, Kraenzler2020, Ramasubbu2022a, Ramasubbu2022b, Ramasubbu2024b}, most energy modeling is performed using linear regression (LR), 
where the target variable is expressed as a linear combination of input features with an additive noise component $\varepsilon$ \cite{Izenmanbook} as:
\begin{equation}\label{LR}
Y = \boldsymbol{x}^{T}\boldsymbol{\beta} + \varepsilon,    
\end{equation}
where $Y$ denotes the target variable, $\boldsymbol{x}$ represents the input feature vector, $\boldsymbol{\beta}$ is the vector of model parameters, and $\varepsilon$ is the error component. 
The model parameters $\boldsymbol{\beta}$ are obtained using a least-squares fitting algorithm \cite{Coleman1996} based on the trust-region-reflective method \cite{Coleman1996a} from measured data. 
The noise is assumed to follow a zero-mean normal distribution with variance $\sigma_n^2$, i.e.,
\begin{equation}\label{error}
\varepsilon \sim \mathcal{N}(0, \sigma_n^2).
\end{equation}
{\color{black}Consequently, the accuracy of LR for encoding energy modeling can be limited by measurement noise \cite{Izenmanbook} and by the assumption of a linear relationship between the model features and encoding energy \cite{Ramasubbu2024b}.}

{\color{black}To account for potentially non-linear relationships between the model features and encoding energy, GPR, a supervised machine learning regression method \cite{rasmussen2006gaussian}, is employed as an alternative energy modeling approach \cite{Kraenzler2024,Reddy2025}.}
In contrast to the parametric LR, GPR is a non-parametric, kernel-based probabilistic model \cite{rasmussen2006gaussian} capable of capturing complex and non-linear interactions between model features. 
It assumes that measurement errors follow a Gaussian distribution with zero mean and variance $\sigma_n^2$ (cf. \eqref{error}).
According to \cite{rasmussen2006gaussian}, a Gaussian process (GP) is defined as
\begin{equation}
f(\boldsymbol{x}) \sim \mathcal{GP}\big(m(\boldsymbol{x}), k(\boldsymbol{x}, \boldsymbol{x}')\big),
\end{equation}
where $m(\boldsymbol{x})$ denotes the mean function and $k(\boldsymbol{x}, \boldsymbol{x}')$ represents the covariance (kernel) function, which quantifies the similarity between input variables.
To predict the target variable $Y$ using GPR, the kernel-based component $f(\boldsymbol{x})$ of the Gaussian Process is combined with a basis function $h(\boldsymbol{x})^{T}\boldsymbol{\gamma}$, yielding:
\begin{equation}
Y = f(\boldsymbol{x}) + h(\boldsymbol{x})^{T}\boldsymbol{\gamma}.
\end{equation}

In this work, {\color{black}the target variable for model training is the averaged encoding energy $\bar{E}_{\mathrm{enc}}$}, and the input variable $\boldsymbol{x}$ corresponds to the feature vector $\boldsymbol{n}_{\mathrm{set}}$. 
{\color{black}The predicted encoding energy is denoted by $\hat{E}_{\mathrm{enc}}$.}
Thus, the GPR model for encoding energy is expressed as:
\begin{equation}
\hat{E}_{\mathrm{enc}} = g\!\left(\boldsymbol{n}_{\mathrm{set}}\right) 
= f\!\left(\boldsymbol{n}_{\mathrm{set}}\right) 
+ h\!\left(\boldsymbol{n}_{\mathrm{set}}\right)^{T}\boldsymbol{\gamma},
\end{equation}
where $f(\boldsymbol{n}_{\mathrm{set}})$ captures non-linear interactions, and 
$h(\boldsymbol{n}_{\mathrm{set}})^{T}\boldsymbol{\gamma}$ denotes the basis function.
A more detailed description of GPR can be found in \cite{rasmussen2006gaussian}.
\vspace{-0.10cm}

%% file: sections/evalMethodology.tex
\section{Evaluation Methodology}\label{sec:evalMethod}
{\color{black}This section describes the methodology used to evaluate the considered encoding energy models, summarized in Table~\ref{tab:energyModels_overview}.
Section~\ref{subsec:evalMetrics} introduces the evaluation metrics for model accuracy, bias, and computational complexity.
Section~\ref{subsec:evalFramework} describes the evaluation framework based on a sequence-disjoint cross-validation strategy.
Finally, Section~\ref{subsec:fs} presents the feature selection procedure used to determine the compact feature subset for the proposed CAHF model.}

\subsection{Evaluation Metrics} \label{subsec:evalMetrics}
The absolute encoding energy varies significantly across sequences and quality levels, often by several orders of magnitude. 
Therefore, we use the relative measure Mean Absolute Percentage Error (MAPE), as in \cite{Ramasubbu2024b, Eichermueller2024, Reddy2025}, to evaluate the performance of energy models.  
This relative measure enables a fair comparison of model accuracy independent of the absolute energy scale and allows meaningful comparison across different encoder configurations and video characteristics.
{\color{black}For a given preset $p$, the MAPE over the $B$ evaluated bit streams is obtained as:
\begin{equation}\label{MAPE}
\bar{\epsilon}_p =
\frac{1}{B}\sum_{b=1}^{B}
\left|
\frac{\hat{E}_{\mathrm{enc},b}-\bar{E}_{\mathrm{enc},b}}
{\bar{E}_{\mathrm{enc},b}}
\right|\cdot 100,
\end{equation}}
{\color{black}where $\hat{E}_{\mathrm{enc},b}$ denotes the modeled encoding energy of bit stream $b$, $\bar{E}_{\mathrm{enc},b}$ the corresponding averaged measured encoding energy (cf. \eqref{avgEnc}), and $B$ denotes the total number of bit streams evaluated for preset $p$.}
In addition, the average MAPE across considered presets $\mathcal{P}$ is denoted by $\bar{\epsilon}$, obtained by averaging $\bar{\epsilon}_p$ across presets as:
\begin{equation}
\bar{\epsilon}=\frac{1}{|\mathcal{P}|}\sum_{p \in \mathcal{P}} \bar{\epsilon}_p .
\end{equation}

{\color{black}As MAPE quantifies only the magnitude of the modeling error, it does not indicate whether a model tends to underestimate or overestimate the measured encoding energy. 
Therefore, the median percentage error (MdPE), denoted by $\tilde{\delta}_p$, the underestimation rate $\rho_p^{-}$, the mean underestimation magnitude $\mu_p^{-}$, and the mean overestimation magnitude $\mu_p^{+}$ are used as complementary bias metrics.
For each bit stream $b$ associated with preset $p$, the signed percentage error is defined as:
\begin{equation}
    \delta_{b,p}=
    \frac{\hat{E}_{\mathrm{enc},b}-\bar{E}_{\mathrm{enc},b}}
    {\bar{E}_{\mathrm{enc},b}}
    \cdot 100,\qquad
\begin{cases}
\delta_{b,p}<0, & \text{underestimation},\\
\delta_{b,p}>0, & \text{overestimation}.
\end{cases}
\end{equation}

The MdPE characterizes the typical direction of the modeling bias while reducing the influence of extreme errors:
\begin{equation}
    \tilde{\delta}_p=\operatorname{median}_{b=1,\ldots,B}\left\{\delta_{b,p}\right\}.
\end{equation}
The sets of underestimated and overestimated bit streams are defined as:
\begin{equation}
    \mathcal{B}_{p}^{-}=\left\{b \mid \delta_{b,p}<0\right\},\qquad\mathcal{B}_{p}^{+}=\left\{b \mid \delta_{b,p}>0\right\}.
\end{equation}
The underestimation rate specifies the percentage of underestimated bit streams:
\begin{equation}
    \rho_p^{-}=\frac{\left|\mathcal{B}_{p}^{-}\right|}{B}\cdot 100.
\end{equation}
A value of $\rho_p^{-}$ close to 50\% indicates a balanced frequency of under- and overestimation, whereas values below or above 50\% indicate tendencies toward overestimation or underestimation, respectively.
Since this rate does not indicate the severity of the errors, the mean underestimation and overestimation magnitudes are calculated as:
\begin{equation}
    \mu_p^{-}=\frac{1}{\left|\mathcal{B}_{p}^{-}\right|}\sum_{b\in\mathcal{B}_{p}^{-}}\left|\delta_{b,p}\right|,\qquad\mu_p^{+}=\frac{1}{\left|\mathcal{B}_{p}^{+}\right|}\sum_{b\in\mathcal{B}_{p}^{+}}\delta_{b,p}.
\end{equation}
Similar to the calculation of the average MAPE $\bar{\epsilon}$, the complementary bias metrics are averaged across all considered presets.
The resulting preset-averaged MdPE, underestimation rate, mean underestimation magnitude, and mean overestimation magnitude are denoted by $\tilde{\delta}$, $\rho^{-}$, $\mu^{-}$, and $\mu^{+}$, respectively.
Although the terms underestimation and overestimation are used, these complementary metrics also apply to prediction models, for which they represent underprediction and overprediction, respectively.

In addition to the accuracy and complementary bias metrics, the computational complexity of the energy models is evaluated using both the computational cost and the relative computational complexity.
For each model and preset $p$, the computational cost is quantified by the elapsed execution time per pixel $\tau_p$, expressed in ns/pixel.
The per-pixel representation normalizes the execution time by the total number of processed pixels, thereby reducing the influence of spatial resolution and the number of encoded frames on the preset-specific average computational cost and enabling a consistent comparison across models and presets.
However, $\tau_p$ alone does not indicate how the computational cost compares with that of the corresponding target encoding, whose execution time varies considerably across presets.
The relative computational complexity $\kappa_p$ therefore relates the computational cost $\tau_p$ to the encoding time per pixel of the corresponding preset and is defined as

\begin{equation}
\kappa_p
=
\left(
\frac{\tau_p-\tau_{\mathrm{enc},p}}
{\tau_{\mathrm{enc},p}}
\right)\cdot 100 ,
\label{eq:relative_complexity}
\end{equation}
where $\tau_p$ denotes the time per pixel required to obtain the model features and perform the subsequent model inference (estimation or prediction), and $\tau_{\mathrm{enc},p}$ denotes the encoding time per pixel of the corresponding target encoding.
Positive values of $\kappa_p$ indicate a computational cost higher than that of the target encoding, whereas negative values indicate a lower computational cost.
The average relative computational complexity $\kappa$ is obtained by averaging $\kappa_p$ across all considered presets for each model.}

\begin{figure}[!t]
    \centering
    \small
    \includegraphics[width=\linewidth]{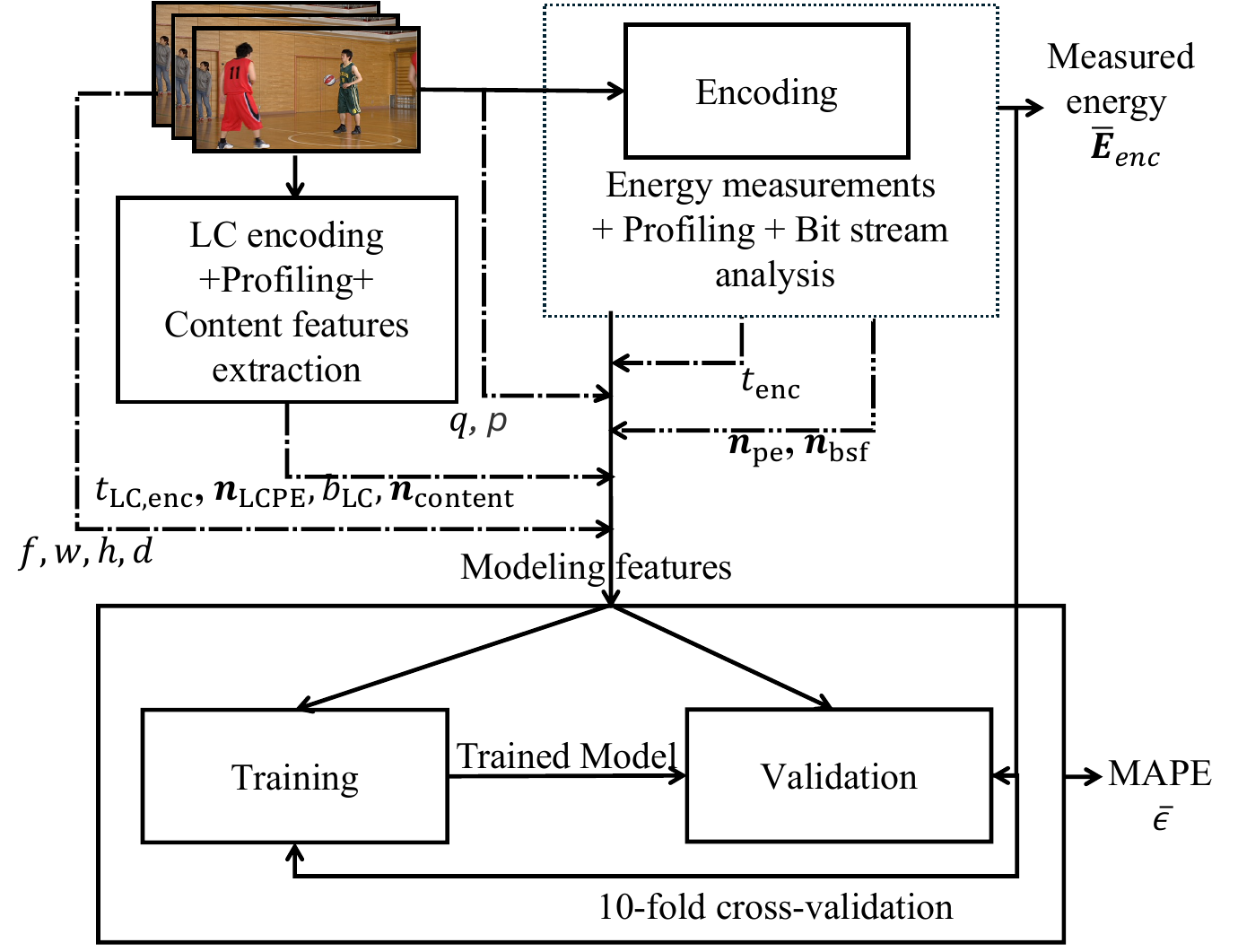}
    \caption{Evaluation workflow for the considered energy models (see Table~\ref{tab:energyModels_overview}). 
    The models are trained and evaluated using GPR with sequence-disjoint 10-fold cross-validation, with accuracy assessed using MAPE and bias and computational complexity using the metrics defined in Section~\ref{subsec:evalMetrics}.}
    \label{fig:evaluation_flow}
    \vspace{-0.30cm}
\end{figure}
\subsection{Evaluation Framework}\label{subsec:evalFramework}
Fig.~\ref{fig:evaluation_flow} illustrates the overall evaluation workflow. The evaluation sequences are encoded using different configurations as specified in Section~\ref{sec:expsetup}. 
The corresponding (averaged) encoding energies $\bar{E}_{\mathrm{enc}}$ are measured as described in Section~\ref{sec:expsetup}.
In addition, the required model features are extracted according to the respective feature vector $\boldsymbol{n}_{\mathrm{set}}$.

{\color{black}To obtain statistically reliable performance estimates while preventing content leakage, we employ a sequence-disjoint 10-fold cross-validation strategy. 
The source sequences are randomly partitioned into ten approximately equal folds. All encoded bit streams originating from the same source sequence, including those generated using different presets and quality levels, are assigned exclusively to the same fold. 
Consequently, no source sequence is shared between the training and validation sets. 
For each cross-validation iteration, nine folds are used to train the regression model, while the remaining fold is used for validation. 
This procedure is repeated ten times so that each fold is used once for validation.
The preset-specific evaluation metrics defined in Section~\ref{subsec:evalMetrics} are calculated using the validation results obtained across the ten cross-validation iterations.}
\input{texTables/evalModels.tex}

The evaluated energy models are summarized in Table~\ref{tab:energyModels_overview}, grouped into estimation and prediction models, along with the corresponding feature set $\boldsymbol{n}_{\mathrm{set}}$ and the number of input features used for modeling.
{\color{black}For each encoder and preset, the energy models are trained and evaluated separately using the corresponding data.
In addition, all models are evaluated using GPR, regardless of the original regression methods used in the literature, with the models implemented in MATLAB using \texttt{fitrgp}.
By using the same regression technique, differences in model performance can be attributed more directly to the descriptive capability of the respective feature sets, thereby enabling a consistent comparison of the modeling feature representations.}

\subsection{Feature Selection for the Proposed CAHF Model} \label{subsec:fs}
{\color{black}For content-aware energy modeling, the complete candidate feature set of the CAHF model, $\boldsymbol{n}_{\mathrm{cahf}}$, comprises the HF features $\boldsymbol{n}_{\mathrm{hf}}$ and the content features $\boldsymbol{n}_{\mathrm{content}}$, resulting in a total of 115 candidate features.
However, directly using all candidate features increases the preprocessing overhead and introduces redundancy, potentially reducing model robustness and increasing the risk of overfitting.
Therefore, feature selection is applied to derive the compact feature subset $\boldsymbol{n}_{\mathrm{cahf}}^{*}$ while limiting the associated preprocessing overhead.

%For this purpose, the Budget-Aware Greedy Feature Selection (BGFS) procedure described in Algorithm~\ref{alg:bgfs} is employed within the sequence-disjoint nested cross-validation procedure, as described in Algorithm~\ref{alg:nestedCV}.
For this purpose, we propose a Budget-Aware Greedy Feature Selection (BGFS) procedure, described in Algorithm~\ref{alg:bgfs}, and employ it within the sequence-disjoint nested cross-validation procedure described in Algorithm~\ref{alg:nestedCV}.
The nested evaluation uses $K_{\mathrm{out}}=10$ outer folds and $K_{\mathrm{in}}=10$ inner folds.
The nested structure separates feature selection from model evaluation to prevent content leakage.
For each outer fold, all bit streams originating from the same source sequence are assigned exclusively to either the outer training set $\mathcal{D}_{o}^{\mathrm{train}}$ or the outer test set $\mathcal{D}_{o}^{\mathrm{test}}$.
The source sequences in $\mathcal{D}_{o}^{\mathrm{train}}$ are further partitioned into sequence-disjoint inner folds, which are used by BGFS for feature selection.
Consequently, BGFS operates exclusively on the outer training data, while the source sequences in $\mathcal{D}_{o}^{\mathrm{test}}$ remain completely unseen during feature selection and are used only for the subsequent outer-fold evaluation.

\input{texTables/algo.tex}

The candidate CAHF feature index set $\mathcal{I}$ comprises all features represented by $\boldsymbol{n}_{\mathrm{cahf}}$.
First, the preprocessing-overhead budget $T_{B}^{(o)}$ is determined according to \eqref{budget} from the encoding times of the considered presets in $\mathcal{D}_{o}^{\mathrm{train}}$.
This budget constrains the preprocessing overhead of the selected feature subset relative to the computational cost of target encoding.
Here, $\mu_{p}^{(o)}$ denotes the mean encoding time of preset $p \in \mathcal{P}$ within $\mathcal{D}_{o}^{\mathrm{train}}$.
The median across the considered presets is used to define the budget because encoding complexity varies substantially across presets.
Compared with the arithmetic mean, the median limits the influence of computationally expensive slow presets and avoids an excessively permissive preprocessing budget.
Subsequently, features with zero variance or identical values across the outer-training samples are removed, yielding the reduced feature index set $\widetilde{\mathcal{I}}^{(o)}$.

\input{texTables/BGFSalgo.tex}

BGFS starts with an empty selected subset $\mathcal{A}^{(o)}$.
At each iteration, each candidate feature in $\widetilde{\mathcal{I}}^{(o)} \setminus \mathcal{A}^{(o)}$ is individually added to the current subset to form the candidate subset $\mathcal{A}'_{i}$.
For each candidate subset, the preprocessing overhead is computed according to \eqref{overhead}, where $c_j^{(o)}$ denotes the preprocessing time associated with feature $j$ determined from the outer-training data of fold $o$. Only candidate subsets satisfying the preprocessing-overhead budget are evaluated further.
When multiple statistical representations of the same underlying content descriptor are selected, the corresponding feature extraction cost is included only once, while the computation time of the selected statistical operators is accounted for separately.
Each feasible candidate subset is evaluated using the sequence-disjoint inner folds $\mathcal{F}_{o}^{\mathrm{in}}$.
%Specifically, for each inner fold, the GPR model is trained using $\mathcal{A}'_{i}$ on the corresponding inner-training data and evaluated on the inner-validation data.
Specifically, for each inner fold and preset, a separate GPR model is trained using $\mathcal{A}'_{i}$ on the corresponding inner-training data and evaluated on the inner-validation data.
After all inner folds have been evaluated, the preset-specific inner-validation MAPE $\bar{\epsilon}_{p,\mathrm{in}}^{(o)}(\mathcal{A}'_{i})$ is computed from the combined inner-validation predictions according to \eqref{MAPE}.
The resulting preset-specific MAPEs are subsequently averaged across the considered presets to obtain the average inner-validation MAPE $\bar{\epsilon}_{\mathrm{in}}^{(o)}(\mathcal{A}'_{i})$ used by BGFS for feature selection.
Thus, for each encoder and outer fold, BGFS determines a single CAHF feature subset jointly based on the prediction performance across all considered presets.
\input{texTables/selected.tex}

Among all feasible candidate subsets, the candidate feature yielding the lowest average MAPE according to \eqref{minMAPE} is selected.
If multiple candidate features yield the same average MAPE, the feature corresponding to the candidate subset with the lower preprocessing overhead is preferred.
If the selected feature reduces the average MAPE relative to the previously selected subset, it is added to $\mathcal{A}^{(o)}$.
The procedure then repeats Step~4 using the updated subset $\mathcal{A}^{(o)}$, whereby already selected features are excluded through $\widetilde{\mathcal{I}}^{(o)} \setminus \mathcal{A}^{(o)}$.
Otherwise, the forward-selection procedure terminates. The procedure also terminates if no remaining candidate subset satisfies the preprocessing-overhead budget.

Finally, BGFS returns the selected CAHF feature index subset $\mathcal{A}^{(o)}$ for the current outer fold, defining the corresponding compact feature subset $\boldsymbol{n}_{\mathrm{cahf}}^{*,(o)}=\boldsymbol{n}_{\mathrm{cahf}}[\mathcal{A}^{(o)}]$.
%Using $\boldsymbol{n}_{\mathrm{cahf}}^{*,(o)}$, the GPR model is retrained on the complete outer training data $\mathcal{D}_{o}^{\mathrm{train}}$ and evaluated on the corresponding untouched outer test data $\mathcal{D}_{o}^{\mathrm{test}}$.
Using $\boldsymbol{n}_{\mathrm{cahf}}^{*,(o)}$, a separate GPR model is retrained for each preset on the corresponding outer training data and evaluated on the corresponding untouched outer test data $\mathcal{D}_{o}^{\mathrm{test}}$.
Repeating this procedure across all outer folds provides a sequence-disjoint evaluation in which feature selection and model assessment remain separated, thereby preventing content leakage from the outer test sequences into the fold-specific CAHF feature subsets.
The outer-test predictions obtained across all outer folds are subsequently used to determine the preset-specific MAPE $\bar{\epsilon}_{p}$, and the corresponding results are reported in Section~\ref{subsec:proposed}.

For each encoder, a representative CAHF feature subset is obtained by retaining the features selected in at least 6 of the $K_{\mathrm{out}}=10$ outer folds.
The resulting subsets are identical for all considered encoders and are therefore summarized as a single feature subset in Table~\ref{tab:selected_features}. 
{\color{black}The representative CAHF subset retains the low-complexity encoding time $t_{\mathrm{LC,enc}}$ together with the resolution $w\cdot h$, quality parameter $q$, number of frames $f$, and bit depth $d$ from the HF feature set, while $b_{\mathrm{LC}}$ is not retained. The selected content features predominantly comprise sequence-level statistics of the temporal SAD and MAD descriptors, complemented by the mean temporal-complexity feature $\mu(h)$ from VCA. 
Since BGFS performs feature selection jointly across the considered presets, the same fold-specific feature subset is used for all preset-specific models within each encoder and outer fold.}
This representative subset is reported to summarize the selected features, whereas the CAHF accuracy is obtained from the outer-test predictions using the corresponding fold-specific feature subsets $\boldsymbol{n}_{\mathrm{cahf}}^{*,(o)}$.
The computational cost and relative computational complexity of CAHF reported in Section~\ref{subsec:complexity} are determined using this representative feature subset.}

%% file: texTables/evalModels.tex
\begin{table}[]
\centering
\small
\caption{{\color{black}Overview of the evaluated energy models with their feature sets $\boldsymbol{n}_{\mathrm{set}}$ and the number of input features.}}
\label{tab:energyModels_overview}
\vspace{-0.30cm}
\renewcommand{\arraystretch}{1.15}

\begin{tabular}{|l|l|l|c|}
\hline
\textbf{Model Type}
& \textbf{Model}
& \begin{tabular}[c]{@{}c@{}}
\textbf{Feature set}\\
$\boldsymbol{n}_{\mathrm{set}}$
\end{tabular}
& \textbf{\# Features} \\
\hline

\multirow{3}{*}{Estimation}
& T \cite{Ramasubbu2022a}
& $t_{\mathrm{enc}}$
& 1 \\ \cline{2-4}

& BSF \cite{Ramasubbu2022b}
& $\boldsymbol{n}_{\mathrm{bsf}}$
& 8 / 20 / 8 \\ \cline{2-4}

& PE \cite{Ramasubbu2024b}
& $\boldsymbol{n}_{\mathrm{pe}}$
& 13 \\
\hline

\multirow{6}{*}{Prediction}
& CAQP \cite{Rodriguez2015}
& $[q,\mathrm{SI}]$
& 2 \\ \cline{2-4}

& LCT \cite{Ramasubbu2022a}
& $t_{\mathrm{LC,enc}}$
& 1 \\ \cline{2-4}

& LCPE \cite{Ramasubbu2024b}
& $\boldsymbol{n}_{\mathrm{lcpe}}$
& 13 \\ \cline{2-4}

& CA \cite{Eichermueller2024}
& $[q,p,E,h]$
& 4 \\ \cline{2-4}

& HF \eqref{proposed1}
& $\boldsymbol{n}_{\mathrm{hf}}$
& 6 \\ \cline{2-4}

& CAHF \eqref{proposed2}
& $\boldsymbol{n}_{\mathrm{cahf}}^{*}$
& 15$^{1}$ \\
\hline

\multicolumn{4}{l}{\footnotesize
\begin{tabular}[t]{@{}l@{}}
$^{1}$Representative CAHF subset obtained from features selected\\
in at least 6 of the 10 outer folds.
\end{tabular}}

\end{tabular}

\vspace{-0.30cm}
\end{table}

%% file: texTables/algo.tex
\begin{algorithm}[!t]
%\small
\fontsize{8.75pt}{10pt}\selectfont
\caption{Sequence-Disjoint Nested Cross-Validation}
\label{alg:nestedCV}

\textbf{Input:}
dataset $\mathcal{D}$,
candidate CAHF feature index set
$\mathcal{I}=\{1,\ldots,|\boldsymbol{n}_{\mathrm{cahf}}|\}$,
feature-acquisition costs $\mathcal{C}$,
presets $\mathcal{P}$,
outer folds $K_{\mathrm{out}}$,
and inner folds $K_{\mathrm{in}}$\\
\textbf{Output:}
selected feature subsets
$\{\mathcal{A}^{(o)}\}_{o=1}^{K_{\mathrm{out}}}$
and preset-specific MAPEs
$\{\bar{\epsilon}_{p}\}_{p\in\mathcal{P}}$

\begin{enumerate}
\setlength{\itemsep}{1pt}

\item Partition the source sequences in $\mathcal{D}$ into
$K_{\mathrm{out}}$ sequence-disjoint outer folds.

\item For each outer fold $o=1,\ldots,K_{\mathrm{out}}$:
\begin{enumerate}
\setlength{\itemsep}{1pt}

\item Let $\mathcal{D}_{o}^{\mathrm{test}}$ denote the data in outer
fold $o$ and define
\begin{equation}
\mathcal{D}_{o}^{\mathrm{train}}
=
\mathcal{D}\setminus\mathcal{D}_{o}^{\mathrm{test}}.
\end{equation}

\item Partition the source sequences in
$\mathcal{D}_{o}^{\mathrm{train}}$
into $K_{\mathrm{in}}$ sequence-disjoint inner folds,
denoted by $\mathcal{F}_{o}^{\mathrm{in}}$.

\item Apply BGFS using the inner folds:
\begin{equation}
\mathcal{A}^{(o)}
=
\operatorname{BGFS}
\left(
\mathcal{D}_{o}^{\mathrm{train}},
\mathcal{I},
\mathcal{C},
\mathcal{P},
\mathcal{F}_{o}^{\mathrm{in}}
\right).
\end{equation}

\item For each preset $p\in\mathcal{P}$, train a GPR model using $\mathcal{A}^{(o)}$ 
on the corresponding outer-training data in $\mathcal{D}_{o}^{\mathrm{train}}$
and evaluate it on the corresponding untouched outer-test data in $\mathcal{D}_{o}^{\mathrm{test}}$.
%\item Train the GPR using $\mathcal{A}^{(o)}$ on the complete
%$\mathcal{D}_{o}^{\mathrm{train}}$ and evaluate it on the untouched
%$\mathcal{D}_{o}^{\mathrm{test}}$.

\end{enumerate}

\item For each preset $p\in\mathcal{P}$, compute the preset-specific
MAPE $\bar{\epsilon}_{p}$ from all outer-test predictions according
to \eqref{MAPE}.

\item Return
$\{\mathcal{A}^{(o)}\}_{o=1}^{K_{\mathrm{out}}}$
and
$\{\bar{\epsilon}_{p}\}_{p\in\mathcal{P}}$.

\end{enumerate}
\end{algorithm}

%% file: texTables/BGFSalgo.tex
\begin{algorithm}[!t]
%\small
\fontsize{8.75pt}{10pt}\selectfont
\caption{Budget-Aware Greedy Feature Selection (BGFS)}
\label{alg:bgfs}

\textbf{Input:}
outer training data $\mathcal{D}_{o}^{\mathrm{train}}$,
candidate feature index set $\mathcal{I}$,
feature-acquisition costs $\mathcal{C}$,
presets $\mathcal{P}$,
and sequence-disjoint inner folds $\mathcal{F}_{o}^{\mathrm{in}}$\\
\textbf{Output:}
selected feature subset $\mathcal{A}^{(o)}$

\begin{enumerate}
\setlength{\itemsep}{1pt}

\item Compute the preprocessing-overhead budget:
\begin{equation}\label{budget}
T_{B}^{(o)}
=
\operatorname{median}
\left\{
\mu_{p}^{(o)} \mid p\in\mathcal{P}
\right\},
\end{equation}
where $\mu_{p}^{(o)}$ is the mean encoding time of preset $p$
within $\mathcal{D}_{o}^{\mathrm{train}}$.

\item Remove features with zero variance or identical values across
the outer-training samples, yielding:
\begin{equation}
\widetilde{\mathcal{I}}^{(o)}
\subseteq
\mathcal{I}.
\end{equation}

\item Initialize:
\[
\mathcal{A}^{(o)}=\emptyset,
\qquad
\bar{\epsilon}_{\mathrm{prev}}^{(o)}=\infty.
\]

\item Repeat:
\begin{enumerate}
\setlength{\itemsep}{1pt}

\item For each candidate feature
$i\in\widetilde{\mathcal{I}}^{(o)}
\setminus\mathcal{A}^{(o)}$, form the candidate subset:
\begin{equation}
\mathcal{A}'_i
=
\mathcal{A}^{(o)}\cup\{i\}.
\end{equation}

\item Compute the preprocessing overhead of each candidate subset:
\begin{equation}\label{overhead}
t_{\mathrm{prep}}^{(o)}(\mathcal{A}'_i)
=
\sum_{j\in\mathcal{A}'_i}c_j^{(o)},
\end{equation}
where $c_j^{(o)}$ denotes the preprocessing time of feature $j$.

\item For each candidate subset satisfying:
\[
t_{\mathrm{prep}}^{(o)}(\mathcal{A}'_i)
\leq T_{B}^{(o)},
\]
\begin{enumerate}
\item Evaluate a GPR model for each preset $p\in\mathcal{P}$ using the sequence-disjoint inner folds $\mathcal{F}_{o}^{\mathrm{in}}$ and compute the preset-specific inner-validation MAPE $\bar{\epsilon}_{p,\mathrm{in}}^{(o)}(\mathcal{A}'_i)$ according to \eqref{MAPE}.

\item Compute the average MAPE across presets:
\begin{equation}
\bar{\epsilon}_{\mathrm{in}}^{(o)}(\mathcal{A}'_i)
=
\frac{1}{|\mathcal{P}|}
\sum_{p\in\mathcal{P}}
\bar{\epsilon}_{p,\mathrm{in}}^{(o)}(\mathcal{A}'_i).
\end{equation}
\end{enumerate}

\item If no feasible candidate subset exists:
terminate.

Else:
select the feasible candidate feature yielding the lowest average MAPE:
\begin{equation}\label{minMAPE}
i^\star
=
\arg\min_{
i:\,
t_{\mathrm{prep}}^{(o)}(\mathcal{A}'_i)\leq T_{B}^{(o)}
}
\bar{\epsilon}_{\mathrm{in}}^{(o)}
(\mathcal{A}'_i).
\end{equation}
For equal average MAPE values, select the candidate feature with the lower preprocessing time.

\item If:
\[
\bar{\epsilon}_{\mathrm{in}}^{(o)}
(\mathcal{A}'_{i^\star})
<
\bar{\epsilon}_{\mathrm{prev}}^{(o)},
\]
update:
\begin{equation}
\mathcal{A}^{(o)}
\leftarrow
\mathcal{A}'_{i^\star},
\qquad
\bar{\epsilon}_{\mathrm{prev}}^{(o)}
\leftarrow
\bar{\epsilon}_{\mathrm{in}}^{(o)}
(\mathcal{A}^{(o)}).
\end{equation}
Otherwise, terminate.

\end{enumerate}

\item Return $\mathcal{A}^{(o)}$.

\end{enumerate}
\vspace{-0.10cm}
\end{algorithm}

%% file: texTables/selected.tex
\begin{table}[!t]
\centering
%\small
\fontsize{8.5pt}{10pt}\selectfont
\caption{{\color{black}Representative CAHF feature subset selected across the outer folds for the considered encoders.}}
\vspace{-0.20cm}
\label{tab:selected_features}

\begin{tabular}{|l|l|}
\hline
\multicolumn{1}{|c|}{\textbf{\shortstack{CAHF\\feature category}}} &
\multicolumn{1}{c|}{\textbf{Selected features}} \\ \hline

HF
&
$t_{\mathrm{LC,enc}},\;
w\cdot h,\;
q,\;
f,\;
d$
\\ \hline

Content
&
\begin{tabular}[c]{@{}l@{}}
$\mu(\mathrm{SAD}),\;
\min(\mathrm{SAD}),\;
p_{10}(\mathrm{SAD})$\\
$p_{50}(\mathrm{SAD}),\;
p_{90}(\mathrm{SAD}),\;
\mu(\mathrm{MAD})$\\
$\min(\mathrm{MAD}),\;
p_{10}(\mathrm{MAD}),\;
p_{90}(\mathrm{MAD})$\\
$\mu(h)$
\end{tabular}
\\ \hline

\end{tabular}

\vspace{-0.30cm}
\end{table}

%% file: sections/evaluation.tex
\section{Evaluation}\label{sec:eval}
{\color{black}This section presents the evaluation results for the considered encoding energy models (cf. Table~\ref{tab:energyModels_overview}) using the methodology described in Section~\ref{sec:evalMethod}.
First, Sections~\ref{subsec:estimation} and~\ref{subsec:prediction} present the accuracy of the estimation and prediction models from the literature, respectively.
Section~\ref{subsec:proposed} then evaluates the accuracy of the proposed HF and CAHF models, including a sensitivity analysis of the HF model.
Subsequently, Section~\ref{subsec:regression} investigates the influence of different regression methods on model accuracy, and Section~\ref{subsec:bias} analyzes model bias.
Finally, Sections~\ref{subsec:complexity} and~\ref{subsec:tradeoff} evaluate the computational complexity of the models and the corresponding accuracy--complexity trade-offs.}
\vspace{-0.10cm}
\subsection{Accuracy of {\color{black}Estimation Models}} \label{subsec:estimation}
\input{texTables/estimation.tex}
Table~\ref{tab:estimation_models} presents the preset-specific and average MAPE values of the T, BSF, and PE estimation models for the considered encoders.
Despite its simplicity, the T model provides consistent estimation accuracy across the considered encoders, yielding average MAPE values of {\color{black}4.87\% for x264, 3.99\% for x265, and 6.63\% for VVenC.
These results indicate that $t_{\mathrm{enc}}$ captures the computational effort of the encoding process reasonably well and, therefore, provides a simple baseline for energy estimation.}

For the BSF model, the relevance of individual features in $\boldsymbol{n}_{\mathrm{bsf}}$ depends on the encoder.
{\color{black}Therefore, encoder-specific subsets are selected using a forward-selection method that iteratively adds the BSF feature yielding the lowest MAPE.
For all three encoders, the BSF model yields the highest average MAPE among the considered estimation models, reaching 7.23\% for x264, 5.49\% for x265, and 10.74\% for VVenC.
These results indicate that, despite encoder-specific selection, the selected bit stream features characterize the energy demand less reliably than $t_{\mathrm{enc}}$ and, where evaluated, $\boldsymbol{n}_{\mathrm{pe}}$.}

As $\boldsymbol{n}_{\mathrm{pe}}$ provides an explicit characterization of the computational workload, the PE model achieves the lowest average MAPE among the considered estimation models, with values of {\color{black}4.37\% for x264 and 3.49\% for x265.
For x264, PE yields lower MAPE than T and BSF for all presets. For x265, however, T yields lower MAPE for the two fastest presets, \textit{ultrafast} and \textit{superfast}, while PE performs better for the remaining presets.

In summary, processor events provide more accurate energy estimates, followed by encoding time and the selected bit stream features.}
\vspace{-0.10cm}

\subsection{Accuracy of {\color{black}Prediction Models}} \label{subsec:prediction}
\input{texTables/prediction_all.tex}
Table~\ref{tab:prediction_models_all} presents the preset-specific and average MAPE values of the CAQP, LCT, LCPE, and CA {\color{black}prediction models}, together with the proposed models, for the considered encoders.
The CAQP model exhibits the highest prediction errors, with average MAPE values of {\color{black}161.27\% for x264, 235.00\% for x265, and 128.48\% for VVenC. 
These large errors indicate that $q$ and $SI$ do not sufficiently capture the encoder workload and corresponding energy demand.}
Compared with CAQP, the LCT model provides substantially higher prediction accuracy, yielding average MAPE values of {\color{black}14.31\% for x264, 15.84\% for x265, and 16.30\% for VVenC. 
These results indicate that $t_{\mathrm{LC,enc}}$ provides a more reliable approximation of encoding energy demand. 
However, the increasing prediction errors toward slower presets indicate that $t_{\mathrm{LC,enc}}$ alone does not fully capture their increased computational workload.}

Among the prediction models from the literature, LCPE achieves the lowest average prediction errors for all three encoders, with average MAPEs of {\color{black}5.60\% for x264, 7.69\% for x265, and 7.34\% for VVenC. 
The consistently low errors indicate that $\boldsymbol{n}_{\mathrm{lcpe}}$ captures the encoder workload more accurately than $t_{\mathrm{LC,enc}}$.}
Compared with the corresponding estimation models, {\color{black}LCPE increases the average MAPE by 1.23~percentage points (pp) and 4.20~pp for x264 and x265, respectively, whereas LCT increases it by 9.44~pp and 11.85~pp.} 
The smaller increase for LCPE indicates that $\boldsymbol{n}_{\mathrm{lcpe}}$ retains more information relevant to the target energy demand than $t_{\mathrm{LC,enc}}$.

The CA model yields average MAPE values of {\color{black}32.70\% for x264, 37.98\% for x265, and 32.80\% for VVenC}, indicating substantially higher prediction errors than the LC-preset-based approaches. 
Although CA combines $q$ and $p$ with the content features $E$ and $h$, these features do not sufficiently reflect encoder-specific energy behavior.

In summary, LC-preset-based modeling approaches achieve substantially higher prediction accuracy than approaches relying only on encoding configuration and content features. 
Among the prediction models from the literature, LCPE provides the most accurate predictions, followed by LCT and CA, while CAQP exhibits the largest errors.
\vspace{-0.10cm}

\subsection{Accuracy of Proposed Models}\label{subsec:proposed}
Table~\ref{tab:prediction_models_all} presents the preset-specific and average MAPE values of the proposed HF and CAHF models together with the prediction models from the literature.
{\color{black}Compared with LCT, HF incorporates the additional characteristics in $\boldsymbol{n}_{\mathrm{hf}}$ and reduces the average MAPE from 14.31\% to 11.63\% for x264, from 15.84\% to 9.19\% for x265, and from 16.30\% to 12.00\% for VVenC.
HF improves prediction accuracy for all x264 presets and for all but \textit{ultrafast} for x265 and \textit{fast} for VVenC. These results indicate that the additional characteristics in $\boldsymbol{n}_{\mathrm{hf}}$ provide complementary information to $t_{\mathrm{LC,enc}}$.}

{\color{black}The sensitivity of the HF features is evaluated for x265 by individually removing each input, with the results reported in Table~\ref{tab:hf_ablation}.
Removing $t_{\mathrm{LC,enc}}$ causes the largest increase in average MAPE at 15.49~pp, indicating its dominant contribution. 
This is followed by $w\cdot h$, $q$, and $d$, whose removal increases the average MAPE by 2.49~pp, 0.99~pp, and 0.52~pp, respectively.
Removing $b_{\mathrm{LC}}$ or $f$ slightly decreases the average MAPE by 0.36~pp and 0.08~pp, respectively, but lower MAPE is obtained for only three of the nine presets in both cases.
The sensitivity analysis therefore identifies $t_{\mathrm{LC,enc}}$ as the strongest predictor within the predefined HF feature set, while $b_{\mathrm{LC}}$ and $f$ are identified as the weaker predictors.
Feature selection is subsequently performed for CAHF using BGFS over the complete combined HF and content feature space, as described in Section~\ref{subsec:fs}.}

{\color{black}Compared with HF, CAHF reduces the average MAPE from 11.63\% to 8.20\% for x264, from 9.19\% to 7.71\% for x265, and from 12.00\% to 7.40\% for VVenC.
CAHF yields lower MAPE for eight of the nine x264 presets, all x265 presets, and four of the five VVenC presets, with HF performing better only for \textit{ultrafast} for x264 and \textit{faster} for VVenC.
Thus, BGFS-based feature selection over the combined HF and content feature space improves prediction accuracy relative to HF across the considered encoders.}

{\color{black}LCPE achieves lower average MAPE than CAHF for all three encoders, with 5.60\% and 8.20\% for x264, 7.69\% and 7.71\% for x265, and 7.34\% and 7.40\% for VVenC, respectively. 
The differences are marginal for x265 and VVenC. At the preset level, CAHF yields lower errors for several faster presets, particularly for x265 and VVenC, whereas LCPE generally yields lower errors toward slower presets.}

{\color{black}In summary, HF improves prediction accuracy over LCT, while CAHF further reduces the prediction error through BGFS-based feature selection over the combined HF and content feature space $\boldsymbol{n}_{\mathrm{cahf}}$.}
\vspace{-0.10cm}
\input{texTables/ablation.tex}

\subsection{Influence of Regression Methods}\label{subsec:regression}
{\color{black}In addition to GPR~\cite{rasmussen2006gaussian}, the evaluated energy models listed in Table~\ref{tab:energyModels_overview} are assessed using Random Forest (RF)~\cite{Breiman2001randomforests}, Boosted Trees (BT)~\cite{Friedman2001boostedtrees}, Kernel Ridge Regression (KRR)~\cite{Saunders1998KKR}, and a Compact Neural Network (NN)~\cite{Hornik1989NN}.
The regression methods are implemented in MATLAB using \texttt{fitrgp} for GPR, \texttt{fitrensemble} with bagged regression trees for RF, \texttt{fitrensemble} with LSBoost for BT, \texttt{fitrkernel} for KRR, and \texttt{fitrnet} for NN. 
For the models from the literature~\cite{Ramasubbu2022a,Ramasubbu2022b,Ramasubbu2024b,Rodriguez2015,Eichermueller2024}, the original model definitions are additionally evaluated. 
Since HF~\eqref{proposed1} and CAHF~\eqref{proposed2} are defined using GPR, LR implemented using \texttt{fitlm} serves as their corresponding reference method.}

{\color{black}Table~\ref{tab:regression_methods} presents the average MAPE $\bar{\epsilon}$ obtained using these regression methods for x265.
For the estimation models, GPR achieves the lowest average MAPE for T and BSF at 3.99\% and 5.49\%, respectively, compared with 10.71\% and 17.98\% using their original model definitions. For PE, NN achieves the lowest average MAPE of 3.26\%, while GPR yields a comparable 3.49\%.
For the prediction models, GPR achieves the lowest average MAPE for CAQP, LCT, CA, HF, and CAHF at 235.00\%, 15.84\%, 37.98\%, 9.19\%, and 7.71\%, respectively. For LCPE, NN achieves the lowest value of 7.35\%, while GPR yields 7.69\%. BT also provides values close to GPR for LCT, CA, and HF, whereas KRR results in substantially higher errors for most models.

In summary, GPR achieves the lowest average MAPE for seven of the nine evaluated energy models and remains close to the lowest values for PE and LCPE. Similar behavior is observed for x264 and VVenC. These results indicate that the differences in model accuracy are not solely attributable to the regression method, as none of the alternative methods consistently improves accuracy across the respective feature sets $\boldsymbol{n}_{\mathrm{set}}$. Therefore, GPR is retained as the common regression method for the comparisons in Sections~\ref{subsec:estimation}--\ref{subsec:proposed}.}
\input{texTables/regression.tex}

\subsection{Model Bias}\label{subsec:bias}
{\color{black}Table~\ref{tab:x265_bias_metrics} presents the average MAPE $\bar{\epsilon}$ and complementary bias metrics for the evaluated energy models of x265. 
Negative and positive errors correspond to under- and overestimation for the estimation models and to under- and overprediction for the prediction models.
For the estimation models, T and PE exhibit nearly unbiased behavior, with median percentage errors of 0.00\%, underestimation rates close to 50\%, and similar under- and overestimation magnitudes.
BSF shows only a small overestimation bias, with a median percentage error of 0.52\%.}

{\color{black}Among the prediction models, LCPE and HF are also nearly unbiased, with median percentage errors close to zero and underprediction rates close to 50\%. 
CAHF exhibits a small overprediction bias, with a median percentage error of 0.57\% and an underprediction rate of 47.40\%.}

{\color{black}LCT and CA show stronger overprediction biases. For LCT, the mean overprediction magnitude of 19.51\% exceeds the corresponding underprediction magnitude of 11.27\%. 
For CA, the underprediction rate remains close to 50\%, but the substantially larger mean overprediction magnitude of 51.10\% compared with 24.01\% for underprediction reveals a clear asymmetry. 
CAQP exhibits the strongest overprediction bias, with a median percentage error of 95.38\% and a mean overprediction magnitude of 327.63\%.}

{\color{black}In summary, T, PE, LCPE, and HF exhibit nearly unbiased behavior, while BSF and CAHF show only small positive biases. 
LCT and CA exhibit stronger overprediction biases, with CAQP showing the most pronounced bias.}
\input{texTables/bias.tex}

\subsection{Computational Complexity Analysis}\label{subsec:complexity}
\input{texTables/complexity_all.tex}

{\color{black}The evaluated energy models (cf. Table~\ref{tab:energyModels_overview}) differ in their feature acquisition requirements and therefore in computational cost, which comprises feature acquisition and model inference. 
Depending on the model, feature acquisition involves target encoding, profiling, bit stream analysis, LC encoding, or content feature extraction. 
Table~\ref{tab:complexity_all} reports the corresponding execution time per pixel $\tau_p$ for x265.

For the estimation models, $\tau_p$ generally increases toward slower target presets because feature acquisition depends on the corresponding target encoding. 
T increases from 4.99~ns/pixel for \textit{ultrafast} to 375.23~ns/pixel for \textit{veryslow}, BSF from 71.91 to 455.49~ns/pixel, and PE from 4586.62 to 169813.31~ns/pixel. 
The substantially higher cost of PE results primarily from profiling the target encoding, while BSF additionally requires bit stream analysis. 
Although T has the lowest cost among the estimation models, the target encoding has to be executed to obtain $t_{\mathrm{enc}}$ before its energy can be estimated.

For the prediction models, $\tau_p$ is independent of the target preset because feature acquisition does not require the corresponding target encoding. 
CA has the lowest cost at 0.47~ns/pixel, followed by LCT and HF at 4.99~ns/pixel, CAHF at 7.99~ns/pixel, CAQP at 124.07~ns/pixel, and LCPE at 4586.62~ns/pixel. 
The high cost of LCPE results from profiling the LC encoding. LCT and HF require the LC encoding, while CAHF additionally requires content feature extraction. 
In contrast, CA and CAQP obtain their features without an LC encoding.

{\color{black}While $\tau_p$ quantifies the absolute computational cost of feature acquisition and model inference, $\kappa_p$ relates this cost to that of the corresponding target encoding. 
Table~\ref{tab:complexity_all} reports $\kappa_p$ for x265 across presets, where positive values indicate that the model computational cost is higher than that of the corresponding target encoding, whereas negative values indicate that it is lower. 
For the estimation models, T has a relative computational complexity of approximately 0\% because obtaining $t_{\mathrm{enc}}$ requires execution of the target encoding itself, while model inference is negligible.
For example, for the x265 \textit{medium} preset, the target encoding time is 19.12~ns/pixel, whereas T requires only $3.18\times10^{-5}$~ns/pixel for inference. 
Similarly, the inference times of the remaining models are several orders of magnitude smaller than their feature acquisition times and therefore have negligible influence on the reported computational costs.
For BSF, $\kappa_p$ decreases from 1340.98\% for \textit{ultrafast} to 21.39\% for \textit{veryslow}.
Its computational cost remains above the target encoding cost because bit stream analysis is performed in addition to target encoding, while its relative contribution decreases toward slower presets. 
The comparatively high analysis cost is also influenced by the employed bit stream analyzers, which are based on encoder reference software and are less optimized than the evaluated encoder implementations.
PE exhibits substantially higher relative computational complexity, decreasing from 91814.26\% to 45156.12\% from \textit{ultrafast} to \textit{veryslow}. 
This results from profiling the target encoding, which remains more than two orders of magnitude more computationally demanding than the corresponding encoding without profiling.

For the prediction models, $\kappa_p$ generally decreases toward slower presets because their computational cost is independent of the target preset, while the target encoding time increases.
LCPE exhibits the highest relative computational complexity, decreasing from 91814.26\% for \textit{ultrafast} to 1122.36\% for \textit{veryslow}, and remains above the target encoding cost across all presets due to LC profiling.
CAQP similarly exceeds the target encoding cost for all presets up to \textit{slow}, but decreases to $-43.67\%$ and $-66.94\%$ for \textit{slower} and \textit{veryslow}, respectively.
For LCT and HF, $\kappa_p$ decreases from approximately 0\% for \textit{ultrafast} to $-98.67\%$ for \textit{veryslow} because the cost of the LC encoding becomes progressively smaller relative to the target encoding.
CAHF follows the same trend but incurs additional content feature extraction cost. 
Its computational cost exceeds that of the target encoding for \textit{ultrafast} and \textit{superfast} by 60.08\% and 2.07\%, respectively, but remains below it from \textit{veryfast} onward, reaching $-97.87\%$ for \textit{veryslow}. 
CA exhibits the lowest relative computational complexity, ranging from $-90.65\%$ to $-99.88\%$, and therefore remains substantially below the target encoding cost across all presets.
Table~\ref{tab:complexity} extends the analysis of HF and CAHF to x264 and VVenC. For x264, HF and CAHF achieve average relative computational complexities of $-35.91\%$ and $-11.80\%$, respectively. 
HF matches the target encoding cost for \textit{ultrafast} and remains below it for all slower presets. 
CAHF exceeds the target encoding cost for the four fastest presets, reaching 37.61\% for \textit{ultrafast}, but remains below it from \textit{fast} onward and decreases to $-78.83\%$ for \textit{veryslow}.
For VVenC, HF and CAHF achieve average relative computational complexities of $-68.60\%$ and $-65.86\%$, respectively. 
For the LC preset \textit{faster}, HF matches the target encoding cost while CAHF exceeds it by 8.72\%. From \textit{fast} onward, both remain below the target encoding cost, reaching $-99.25\%$ and $-99.19\%$, respectively, for \textit{slower}. The smaller difference between HF and CAHF for VVenC indicates that the additional content feature extraction cost becomes comparatively small relative to the higher target encoding times.
The reported computational costs represent average values for predicting one bit stream independently and do not account for the reuse of features across multiple target configurations.
In practice, sequence-level content features can be reused across different presets and quality settings of the same sequence, while LC-derived features can be reused across target presets for the corresponding quality setting.
As this reuse is not considered in their calculation, the reported relative computational complexities of the prediction models can be regarded as conservative: for presets with negative $\kappa_p$, the actual computational savings could be larger, whereas for presets with positive $\kappa_p$, the additional computational cost could be smaller when feature reuse is considered.

In summary, computational complexity is primarily determined by feature acquisition. 
Profiling-based PE and LCPE incur the highest complexity, while T requires approximately no additional computational effort beyond the target encoding. 
Among the prediction models, LCT, HF, CAHF, and CA remain below the target encoding cost for most presets. 
Across all three encoders, HF and CAHF remain below the target encoding cost on average, with their relative computational complexity decreasing toward slower presets.}
\input{texTables/complexity.tex}}

\subsection{Accuracy--Complexity Trade-off} \label{subsec:tradeoff}
\begin{figure}[]
    \centering
    \includegraphics[width=\linewidth]{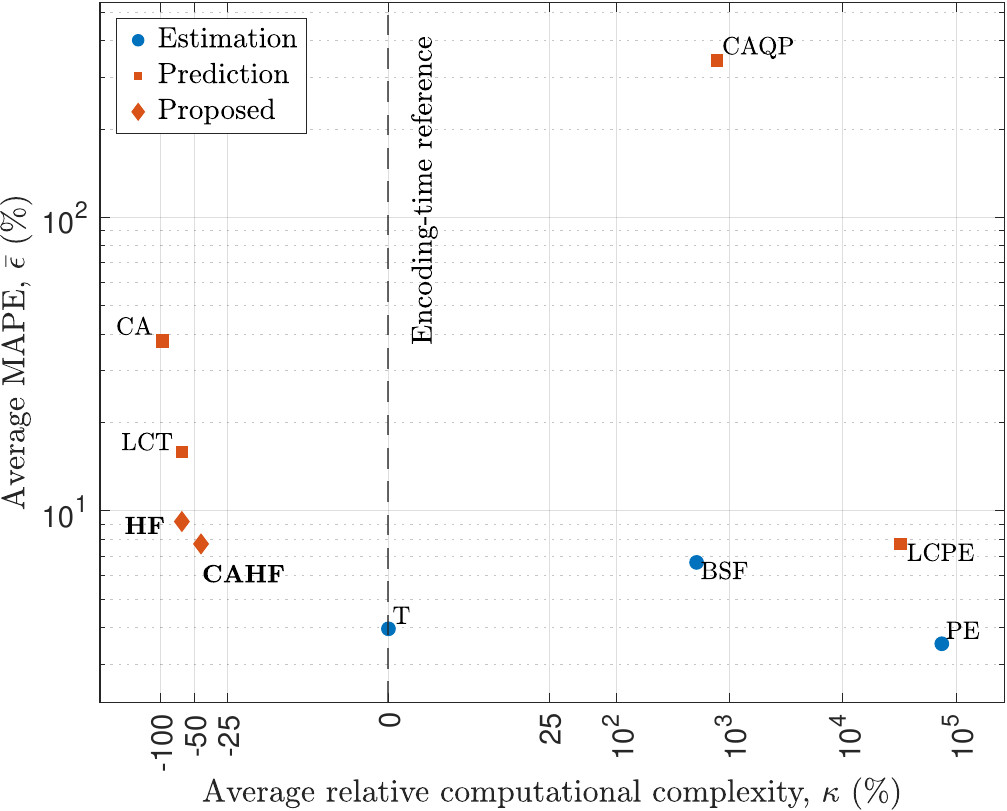}
    \caption{{\color{black}Trade-off between average MAPE $\bar{\epsilon}$ and average relative computational complexity $\kappa$ for x265 across presets. Each point represents an evaluated energy model, with the lower-left region indicating lower error and complexity. The horizontal axis uses a signed logarithmic scale to represent negative and positive $\kappa$ values over several orders of magnitude, with $\kappa=0$ denoting the encoding time reference.}}
    \label{fig:mape_complexity_tradeoff_x265}
\end{figure}

{\color{black}Fig.~\ref{fig:mape_complexity_tradeoff_x265} illustrates the trade-off between average MAPE $\bar{\epsilon}$ and average relative computational complexity $\kappa$ for x265 across presets. 
Models toward the lower-left region provide a more favorable combination of low prediction error and low computational complexity.
PE and LCPE provide high accuracy but incur the largest computational complexities, with $\kappa=74230.56\%$ and $32275.07\%$, respectively. 
PE achieves the lowest average MAPE among the estimation models at 3.49\% and is therefore suitable for detailed post-encoding analysis when profiling overhead is acceptable. 
LCPE achieves a low prediction error of 7.69\%, but its profiling requirements limit its applicability in large-scale evaluations and encoder-optimization workflows. 

BSF reduces the complexity to 514.47\% with an average MAPE of 5.49\%, but still exceeds the target encoding cost because bit stream analysis is performed after encoding. 
It is therefore more suitable when the encoded bit stream is already available.
Among the estimation models, T provides the most favorable trade-off, combining an average MAPE of 3.99\% with approximately 0\% relative computational complexity and requiring neither profiling nor bit stream analysis.
However, because $t_{\mathrm{enc}}$ is available only after executing the target encoding, T cannot support energy prediction before encoding.

Among the prediction models, LCT achieves a low relative computational complexity of $-64.78\%$ but a higher average MAPE of 15.84\%, while CA has the lowest complexity at $-96.71\%$ but a substantially higher MAPE of 37.98\%. 
CAQP exhibits an unfavorable trade-off with $\kappa=775.73\%$ and an average MAPE of 235.00\%.
The proposed HF model retains the relative computational complexity of LCT at $-64.78\%$ while reducing the average MAPE from 15.84\% to 9.19\%, showing that the additional encoding and sequence characteristics improve prediction accuracy without increasing computational cost.
CAHF further reduces the average MAPE to 7.71\% with a moderate increase in relative computational complexity to $-43.61\%$. 
Its prediction accuracy is comparable to LCPE at 7.69\%, while avoiding the corresponding profiling overhead.

In summary, HF provides a low-complexity prediction alternative, whereas CAHF offers a favorable accuracy--complexity trade-off when higher prediction accuracy is required before executing computationally expensive target presets, such as in large-scale evaluations, encoder-configuration selection, and energy-aware encoder optimization.}

%% file: texTables/estimation.tex
\begin{table}[]

\caption{{\color{black}Preset-specific MAPE $\bar{\epsilon}_p$ and average MAPE $\bar{\epsilon}$ across presets for the estimation models~\cite{Ramasubbu2022a,Ramasubbu2022b,Ramasubbu2024b}. The lowest values are in bold.}}

\label{tab:estimation_models}

\centering

\fontsize{8.5pt}{10pt}\selectfont

\setlength{\tabcolsep}{4pt}

\vspace{-0.30cm}

\begin{tabular}{|l||r|r|r||r|r|r||r|r|}

\hline

\multirow{3}{*}{\textbf{Preset}}
& \multicolumn{8}{c|}{\textbf{MAPE, }$\boldsymbol{\bar{\epsilon}_p}$ \textbf{ (\%)}} \\ \cline{2-9}

& \multicolumn{3}{c||}{\textbf{x264}}
& \multicolumn{3}{c||}{\textbf{x265}}
& \multicolumn{2}{c|}{\textbf{VVenC}} \\ \cline{2-9}

& \textbf{T}
& \textbf{BSF}
& \textbf{PE}
& \textbf{T}
& \textbf{BSF}
& \textbf{PE}
& \textbf{T}
& \textbf{BSF}
\\ \hline 

\textit{ultrafast}
& 3.53 & 5.16 & \textbf{2.73}
& \textbf{3.55} & 5.49 & 4.20
& N/A & N/A \\ \hline

\textit{superfast}
& 5.42 & 6.39 & \textbf{4.30}
& \textbf{2.65} & 5.70 & 3.37
& N/A & N/A \\ \hline

\textit{veryfast}
& 4.98 & 8.59 & \textbf{4.83}
& 3.52 & 4.92 & \textbf{2.33}
& N/A & N/A \\ \hline

\textit{faster}
& 4.02 & 5.61 & \textbf{3.41}
& 3.52 & 4.80 & \textbf{2.36}
& \textbf{6.36} & 6.86 \\ \hline

\textit{fast}
& 5.06 & 7.30 & \textbf{4.83}
& 2.32 & 3.92 & \textbf{2.13}
& \textbf{7.37} & 9.28 \\ \hline

\textit{medium}
& 3.43 & 6.94 & \textbf{2.97}
& 4.18 & 5.07 & \textbf{2.33}
& \textbf{6.71} & 13.03 \\ \hline

\textit{slow}
& 6.56 & 7.51 & \textbf{5.85}
& 4.36 & 5.97 & \textbf{4.06}
& \textbf{7.11} & 11.51 \\ \hline

\textit{slower}
& 5.03 & 7.11 & \textbf{4.96}
& 5.85 & 7.08 & \textbf{4.93}
& \textbf{5.59} & 13.01 \\ \hline

\textit{veryslow}
& 5.79 & 10.46 & \textbf{5.46}
& 5.99 & 6.46 & \textbf{5.69}
& N/A & N/A \\ \hline

\multicolumn{1}{|c||}{
\begin{tabular}[c]{@{}c@{}}
$\boldsymbol{\bar{\epsilon}}$\\
(\textbf{avg.} $\boldsymbol{\bar{\epsilon}_p}$)
\end{tabular}}
& 4.87 & 7.23 & \textbf{4.37}
& 3.99 & 5.49 & \textbf{3.49}
& \textbf{6.63} & 10.74 \\ \hline

\end{tabular}

\vspace{-0.30cm}

\end{table}

%% file: texTables/prediction_all.tex
\begin{table*}[!t]

\centering

\caption{{\color{black}Preset-specific MAPE $\bar{\epsilon}_p$ and average MAPE $\bar{\epsilon}$ across presets for the prediction models from the literature~\cite{Rodriguez2015,Ramasubbu2022a,Ramasubbu2024b,Eichermueller2024} and the proposed models defined in \eqref{proposed1} and \eqref{proposed2}. The lowest values are in bold.}}

\label{tab:prediction_models_all}

\fontsize{8.5pt}{10pt}\selectfont
\setlength{\tabcolsep}{2.25pt}

\vspace{-0.30cm}

\begin{tabular}{|l||r|r|r|r|r|r||r|r|r|r|r|r||r|r|r|r|r|r|}

\hline

\multirow{4}{*}{\textbf{Preset}}
& \multicolumn{18}{c|}{\textbf{MAPE, }$\boldsymbol{\bar{\epsilon}_p}$ \textbf{ (\%)}} \\ \cline{2-19}

& \multicolumn{6}{c||}{\textbf{x264}}
& \multicolumn{6}{c||}{\textbf{x265}}
& \multicolumn{6}{c|}{\textbf{VVenC}} \\ \cline{2-19}

& \multicolumn{4}{c|}{\textbf{Prediction}}
& \multicolumn{2}{c||}{\textbf{Proposed}}
& \multicolumn{4}{c|}{\textbf{Prediction}}
& \multicolumn{2}{c||}{\textbf{Proposed}}
& \multicolumn{4}{c|}{\textbf{Prediction}}
& \multicolumn{2}{c|}{\textbf{Proposed}} \\ \cline{2-19}

& \textbf{CAQP}
& \textbf{LCT}
& \textbf{LCPE}
& \textbf{CA}
& \textbf{HF}
& \textbf{CAHF}
& \textbf{CAQP}
& \textbf{LCT}
& \textbf{LCPE}
& \textbf{CA}
& \textbf{HF}
& \textbf{CAHF}
& \textbf{CAQP}
& \textbf{LCT}
& \textbf{LCPE}
& \textbf{CA}
& \textbf{HF}
& \textbf{CAHF}
\\ \hline \hline

\textit{ultrafast}
& 164.69 & 3.53 & 2.73 & 14.65 & \textbf{2.70} & 3.67
& 215.99 & \textbf{3.55} & 4.20 & 24.49 & 3.74 & 3.57
& N/A & N/A & N/A & N/A & N/A & N/A
\\ \hline

\textit{superfast}
& 163.13 & 8.72 & 4.34 & 23.38 & 7.51 & \textbf{3.71}
& 219.82 & 12.57 & \textbf{5.45} & 31.75 & 6.23 & 5.84
& N/A & N/A & N/A & N/A & N/A & N/A
\\ \hline

\textit{veryfast}
& 139.82 & 12.27 & \textbf{4.87} & 31.42 & 10.10 & 7.37
& 231.19 & 13.00 & 8.60 & 36.10 & 8.62 & \textbf{5.95}
& N/A & N/A & N/A & N/A & N/A & N/A
\\ \hline

\textit{faster}
& 154.46 & 15.51 & \textbf{6.78} & 29.29 & 12.65 & 7.47
& 231.49 & 12.74 & 8.09 & 36.25 & 8.80 & \textbf{5.31}
& 141.60 & 6.36 & \textbf{3.85} & 27.20 & 4.84 & 5.90
\\ \hline

\textit{fast}
& 151.11 & 15.59 & 5.99 & 32.40 & 12.93 & \textbf{5.42}
& 223.52 & 8.30 & 8.18 & 32.49 & 7.93 & \textbf{4.98}
& 133.65 & 7.61 & 6.32 & 24.21 & 7.72 & \textbf{4.79}
\\ \hline

\textit{medium}
& 154.14 & 15.76 & \textbf{6.75} & 32.33 & 13.33 & 9.80
& 259.98 & 16.95 & \textbf{7.75} & 40.42 & 9.44 & 8.96
& 128.02 & 12.32 & 7.02 & 30.97 & 11.18 & \textbf{5.25}
\\ \hline

\textit{slow}
& 158.32 & 19.34 & \textbf{6.47} & 34.38 & 15.47 & 12.55
& 266.78 & 18.36 & \textbf{9.33} & 47.51 & 12.18 & 10.69
& 123.33 & 22.14 & \textbf{8.65} & 32.86 & 14.34 & 10.01
\\ \hline

\textit{slower}
& 180.77 & 18.49 & \textbf{7.08} & 48.04 & 14.34 & 11.50
& 223.59 & 26.89 & \textbf{8.65} & 41.66 & 12.78 & 11.67
& 115.81 & 33.08 & \textbf{10.85} & 48.74 & 21.91 & 11.04
\\ \hline

\textit{veryslow}
& 184.99 & 19.58 & \textbf{5.36} & 48.42 & 15.60 & 12.29
& 242.68 & 30.23 & \textbf{9.01} & 51.13 & 12.95 & 12.38
& N/A & N/A & N/A & N/A & N/A & N/A
\\ \hline \hline

\multicolumn{1}{|c||}{
\begin{tabular}[c]{@{}c@{}}
$\boldsymbol{\bar{\epsilon}}$\\
(\textbf{avg.} $\boldsymbol{\bar{\epsilon}_p}$)
\end{tabular}}
& 161.27 & 14.31 & \textbf{5.60} & 32.70 & 11.63 & 8.20
& 235.00 & 15.84 & \textbf{7.69} & 37.98 & 9.19 & 7.71
& 128.48 & 16.30 & \textbf{7.34} & 32.80 & 12.00 & 7.40
\\ \hline

\end{tabular}

\vspace{-0.30cm}

\end{table*}

%% file: texTables/ablation.tex
\begin{table}[!t]

\centering

\caption{{\color{black}Sensitivity analysis of the HF features for x265. $\Delta\bar{\epsilon}$ denotes the change in average MAPE after feature removal in percentage points.}}

\label{tab:hf_ablation}

\fontsize{8.5pt}{9pt}\selectfont
\setlength{\tabcolsep}{4pt}
\renewcommand{\arraystretch}{0.90}

\begin{tabular}{|l|c|c|}

\hline

\textbf{Removed feature} &
$\boldsymbol{\Delta\bar{\epsilon}}$ \textbf{(pp)} &
\textbf{Lower-MAPE presets} \\

\hline

$b_{\mathrm{LC}}$     & $-0.36$  & $3/9$ \\ \hline
$t_{\mathrm{LC,enc}}$ & $+15.49$ & $0/9$ \\ \hline
$q$                   & $+0.99$  & $1/9$ \\ \hline
$f$                   & $-0.08$  & $3/9$ \\ \hline
$w \cdot h$           & $+2.49$  & $0/9$ \\ \hline
$d$                   & $+0.52$  & $4/9$ \\ \hline

\end{tabular}

\end{table}

%% file: texTables/regression.tex
\begin{table}[!t]

\centering

\caption{{\color{black}Average MAPE $\bar{\epsilon}$ (\%) of the evaluated energy models for x265 using different regression methods. The lowest values are in bold.}}

\label{tab:regression_methods}

\fontsize{8.5pt}{10pt}\selectfont
\setlength{\tabcolsep}{2.75pt}

\begin{tabular}{|c|l||r|r|r|r|r|r|}
\hline

\textbf{Type} & 
\textbf{Model} &
\textbf{Orig./LR} &
\textbf{RF} &
\textbf{BT} &
\textbf{KRR} &
\textbf{NN} &
\textbf{GPR} \\
\hline \hline

\multirow{3}{*}{\textbf{Est.}}
& T   & 10.71 & 6.39 & 5.44 & 41.33 & 5.23 & \textbf{3.99} \\ \cline{2-8}

& BSF & 17.98 & 16.36 & 13.50 & 106.84 & 19.40 & \textbf{5.49} \\ \cline{2-8}

& PE  & 9.00 & 7.38 & 6.11 & 31.82 & \textbf{3.26} & 3.49 \\
\hline

\multirow{6}{*}{\textbf{Pred.}}
& CAQP & 262.58 & 235.59 & 265.50 & 254.97 & 246.24 & \textbf{235.00} \\ \cline{2-8}

& LCT  & 23.00 & 16.37 & 16.01 & 35.56 & 17.81 & \textbf{15.84} \\ \cline{2-8}

& LCPE & 8.92 & 10.80 & 10.11 & 34.01 & \textbf{7.35} & 7.69 \\ \cline{2-8}

& CA   & 113.84 & 63.97 & 39.70 & 94.91 & 51.07 & \textbf{37.98} \\ \cline{2-8}

& HF   & 27.82 & 24.86 & 9.48 & 54.95 & 13.00 & \textbf{9.19} \\ \cline{2-8}

& CAHF & 14.87 & 12.80 & 10.08 & 35.28 & 16.99 & \textbf{7.71} \\
\hline

\end{tabular}

\vspace{-0.20cm}

\end{table}

%% file: texTables/bias.tex
\begin{table}[t]

\centering

%\caption{{\color{red}Average MAPE $\bar{\epsilon}$ and bias metrics (\%) of the evaluated energy models for x265. The bias metrics $\widetilde{\delta}$, $\rho^{-}$, $\mu^{-}$, and $\mu^{+}$ are defined in Section~\ref{subsec:evalMetrics}.}}
\caption{{\color{black}Average MAPE $\bar{\epsilon}$ and bias metrics $\widetilde{\delta}$, $\rho^{-}$, $\mu^{-}$, and $\mu^{+}$ (\%) of the evaluated energy models for x265, as defined in Section~\ref{subsec:evalMetrics}.}}

\label{tab:x265_bias_metrics}

\vspace{-0.20cm}

\fontsize{8.5pt}{10pt}\selectfont
\setlength{\tabcolsep}{4pt}

\begin{tabular}{|c|l|r|r|r|r|r|}

\hline

\textbf{Type} &
\textbf{Model} &
$\boldsymbol{\bar{\epsilon}}$ (\%) &
$\boldsymbol{\widetilde{\delta}}$ (\%) &
$\boldsymbol{\rho^{-}}$ (\%) &
$\boldsymbol{\mu^{-}}$ (\%) &
$\boldsymbol{\mu^{+}}$ (\%) \\

\hline \hline

\multirow{3}{*}{\textbf{Est.}}
& T   & 3.99 & 0.00 & 50.09 & 3.44 & 4.52 \\ \cline{2-7}
& BSF & 5.49 & 0.52 & 46.27 & 5.53 & 5.26 \\ \cline{2-7 }
& PE  & 3.49 & 0.00 & 49.87 & 3.78 & 3.25 \\

\hline \hline

\multirow{6}{*}{\textbf{Pred.}}
& LCT  & 15.84 & 2.66  & 44.44 & 11.27 & 19.51 \\ \cline{2-7}
& LCPE & 7.69  & -0.01 & 49.87 & 7.68  & 7.75  \\ \cline{2-7}
& CAQP & 235.00 & 95.38 & 33.68 & 52.37 & 327.63 \\ \cline{2-7}
& CA   & 37.98 & 2.37  & 47.83 & 24.01 & 51.10 \\ \cline{2-7}
& HF   & 9.19  & -0.18 & 50.52 & 9.01  & 9.40  \\ \cline{2-7}
& CAHF & 7.71  & 0.57  & 47.40 & {\color{black}7.14}  & {\color{black}8.24} \\

\hline

\end{tabular}

\end{table}

%% file: texTables/complexity_all.tex
\begin{table*}[t]

\centering

\caption{{\color{black}Execution time per pixel $\tau_p$ (ns/pixel) and relative computational complexity $\kappa_p$ (\%) of the evaluated energy models across x265 presets. The final row reports the average relative computational complexity $\kappa$ across presets.}}

\label{tab:complexity_all}

\vspace{-0.20cm}

\fontsize{8.5pt}{10pt}\selectfont
\setlength{\tabcolsep}{1.25pt}

\begin{tabular}{|l||r|r|r|r|r|r|r|r||r|r|r|r|r|r|r|r|}

\hline

\multirow{3}{*}{\textbf{Preset}}
& \multicolumn{8}{c||}{\textbf{Execution time per pixel, }$\boldsymbol{\tau_p}$ \textbf{ [ns/pixel]}}
& \multicolumn{8}{c|}{\textbf{Relative computational complexity, }$\boldsymbol{\kappa_p}$ \textbf{ [\%]}}
\\ \cline{2-17}

& \multicolumn{3}{c|}{\textbf{Estimation}}
& \multicolumn{5}{c||}{\textbf{Prediction}}
& \multicolumn{3}{c|}{\textbf{Estimation}}
& \multicolumn{5}{c|}{\textbf{Prediction}}
\\ \cline{2-17}

& \multicolumn{1}{c|}{\textbf{PE}}
& \multicolumn{1}{c|}{\textbf{BSF}}
& \multicolumn{1}{c|}{\textbf{T}}
& \multicolumn{1}{c|}{\rotatebox{90}{\textbf{LCPE}}}
& \multicolumn{1}{c|}{\rotatebox{90}{\textbf{CAQP}}}
& \multicolumn{1}{c|}{\rotatebox{90}{{\color{black}\textbf{CAHF}}}}
& \multicolumn{1}{c|}{\rotatebox{90}{{\color{black}\textbf{LCT/HF}}}}
& \multicolumn{1}{c||}{\rotatebox{90}{\textbf{CA}}}
& \multicolumn{1}{c|}{\textbf{PE}}
& \multicolumn{1}{c|}{\textbf{BSF}}
& \multicolumn{1}{c|}{\textbf{T}}
& \multicolumn{1}{c|}{\rotatebox{90}{\textbf{LCPE}}}
& \multicolumn{1}{c|}{\rotatebox{90}{\textbf{CAQP}}}
& \multicolumn{1}{c|}{\rotatebox{90}{{\color{black}\textbf{CAHF}}}}
& \multicolumn{1}{c|}{\rotatebox{90}{{\color{black}\textbf{LCT/HF}}}}
& \multicolumn{1}{c|}{\rotatebox{90}{\textbf{CA}}}
\\ \hline \hline

\textit{ultrafast}
& 4586.62
& 71.91
& 4.99
& \multirow{9}{*}{4586.62}
& \multirow{9}{*}{124.07}
& \multirow{9}{*}{{\color{black}7.99}}
& \multirow{9}{*}{{\color{black}4.99}}
& \multirow{9}{*}{0.47}
& 91814.26
& 1340.98
& \multirow{9}{*}{{\color{black}0.00}}
& 91814.26
& 2386.23
& {\color{black}60.08}
& {\color{black}0.00}
& -90.65
\\ \cline{1-4}\cline{10-11}\cline{13-17}

\textit{superfast}
& 6986.55
& 82.47
& 7.83
& & & & &
& 89168.18
& 953.67
&
& 58503.92
& 1485.20
& {\color{black}2.07}
& {\color{black}-36.24}
& -94.04
\\ \cline{1-4}\cline{10-11}\cline{13-17}

\textit{veryfast}
& 11012.18
& 88.45
& 12.58
& & & & &
& 87410.50
& 602.89
&
& 36348.49
& 885.91
& {\color{black}-36.52}
& {\color{black}-60.35}
& -96.29
\\ \cline{1-4}\cline{10-11}\cline{13-17}

\textit{faster}
& 11012.84
& 88.50
& 12.65
& & & & &
& 86971.36
& 599.69
&
& 36163.42
& 880.91
& {\color{black}-36.84}
& {\color{black}-60.55}
& -96.31
\\ \cline{1-4}\cline{10-11}\cline{13-17}

\textit{fast}
& 12210.61
& 89.57
& 14.81
& & & & &
& 82333.46
& 504.65
&
& 30864.12
& 737.56
& {\color{black}-46.07}
& {\color{black}-66.31}
& -96.85
\\ \cline{1-4}\cline{10-11}\cline{13-17}

\textit{medium}
& 13761.36
& 95.92
& 19.12
& & & & &
& 71881.66
& 401.75
&
& 23891.27
& 548.95
& {\color{black}-58.22}
& {\color{black}-73.90}
& -97.56
\\ \cline{1-4}\cline{10-11}\cline{13-17}

\textit{slow}
& 30496.27
& 124.44
& 46.40
& & & & &
& 65628.02
& 168.20
&
& 9785.45
& 167.40
& {\color{black}-82.78}
& {\color{black}-89.24}
& -98.99
\\ \cline{1-4}\cline{10-11}\cline{13-17}

\textit{slower}
& 105312.55
& 301.81
& 220.27
& & & & &
& 47711.47
& 37.02
&
& 1982.31
& -43.67
& {\color{black}-96.37}
& {\color{black}-97.73}
& -99.79
\\ \cline{1-4}\cline{10-11}\cline{13-17}

\textit{veryslow}
& 169813.31
& 455.49
& 375.23
& & & & &
& 45156.12
& 21.39
&
& 1122.36
& -66.94
& {\color{black}-97.87}
& {\color{black}-98.67}
& -99.88
\\ \hline \hline

\multicolumn{1}{|c||}{
\begin{tabular}[c]{@{}c@{}}
$\boldsymbol{\kappa}$\\
(\textbf{avg.} $\boldsymbol{\kappa_p}$)
\end{tabular}}
& \multicolumn{8}{c||}{--}
& 74230.56
& 514.47
& {\color{black}0.00}
& 32275.07
& 775.73
& {\color{black}-43.61}
& {\color{black}-64.78}
& -96.71
\\ \hline

\end{tabular}

\vspace{-0.20cm}

\end{table*}

%% file: texTables/complexity.tex
\begin{table}[]
\centering
\small

%\caption{{\color{black}Relative computational complexity of the proposed HF and CAHF models across encoder presets for x264 and VVenC. $\kappa_p$ denotes the relative computational complexity for preset $p$, and $\kappa$ denotes the average across the considered presets.}}
\caption{{\color{black}Preset-specific relative computational complexity $\kappa_p$ and average $\kappa$ across presets for the proposed HF and CAHF models for x264 and VVenC.}}
\vspace{-0.30cm}

\fontsize{8pt}{10pt}\selectfont
\setlength{\tabcolsep}{3pt}

\begin{tabular}{|l||
>{\centering\arraybackslash}m{1.45cm}|
>{\centering\arraybackslash}m{1.45cm}||
>{\centering\arraybackslash}m{1.45cm}|
>{\centering\arraybackslash}m{1.45cm}|}

\hline

\multirow{3}{*}{\textbf{Preset}}
& \multicolumn{4}{c|}{
\textbf{Relative computational complexity, }
$\boldsymbol{\kappa_p}$ \textbf{[\%]}} \\

\cline{2-5}

& \multicolumn{2}{c||}{\textbf{x264}}
& \multicolumn{2}{c|}{\textbf{VVenC}} \\

\cline{2-5}

& \begin{tabular}[c]{@{}c@{}}
\textbf{HF}\\
\eqref{proposed1}
\end{tabular}
&
\begin{tabular}[c]{@{}c@{}}
\textbf{CAHF}\\
\eqref{proposed2}
\end{tabular}
&
\begin{tabular}[c]{@{}c@{}}
\textbf{HF}\\
\eqref{proposed1}
\end{tabular}
&
\begin{tabular}[c]{@{}c@{}}
\textbf{CAHF}\\
\eqref{proposed2}
\end{tabular}
\\

\hline \hline

\textit{ultrafast}
& \textit{0.00}
& \textbf{37.61}
& N/A
& N/A \\ \hline

\textit{superfast}
& \textit{-5.53}
& \textbf{30.01}
& N/A
& N/A \\ \hline

\textit{veryfast}
& \textit{-10.56}
& \textbf{23.08}
& N/A
& N/A \\ \hline

\textit{faster}
& \textit{-20.35}
& \textbf{9.60}
& \textit{0.00}
& \textbf{8.72} \\ \hline

\textit{fast}
& \textit{-31.01}
& \textbf{-5.06}
& \textit{-58.07}
& \textbf{-54.42} \\ \hline

\textit{medium}
& \textit{-39.73}
& \textbf{-17.07}
& \textit{-88.93}
& \textbf{-87.96} \\ \hline

\textit{slow}
& \textit{-55.23}
& \textbf{-38.39}
& \textit{-96.75}
& \textbf{-96.47} \\ \hline

\textit{slower}
& \textit{-76.12}
& \textbf{-67.14}
& \textit{-99.25}
& \textbf{-99.19} \\ \hline

\textit{veryslow}
& \textit{-84.62}
& \textbf{-78.83}
& N/A
& N/A \\ \hline \hline

$\boldsymbol{\kappa}$
(\textbf{avg. $\boldsymbol{\kappa_p}$})
& \textit{-35.91}
& \textbf{-11.80}
& \textit{-68.60}
& \textbf{-65.86} \\

\hline

\end{tabular}

\label{tab:complexity}

\vspace{-0.30cm}

\end{table}

%% file: sections/conclusion.tex
\section{Conclusion}\label{sec:conclusion}

This work presents a unified evaluation of encoding energy models and investigates their applicability across software encoders of AVC, HEVC, and VVC. 
The results reveal a clear trade-off between prediction accuracy and computational complexity: models relying on detailed encoder analysis or profiling can achieve high accuracy but incur substantial computational cost, whereas lightweight prediction approaches generally exhibit higher errors.
To improve this trade-off, two energy prediction models are proposed. The first combines low-complexity encoding features with high-level encoding and sequence characteristics, while the second additionally incorporates content information and applies budget-aware feature selection over the complete combined feature space to obtain a compact representation. 
The content-aware model achieves average MAPEs of 8.20\%, 7.71\%, and 7.40\% for x264, x265, and VVenC, respectively, with corresponding average relative computational complexities of $-11.80\%$, $-43.61\%$, and $-65.86\%$. 
Overall, the results demonstrate that combining low-complexity encoding information with encoding, sequence, and selected content characteristics enables accurate energy prediction with a favorable accuracy--complexity trade-off without requiring processor-event profiling or execution of computationally expensive target presets. In future work, we plan to extend the proposed modeling framework to hardware platforms and integrate the proposed models into encoder optimization and configuration selection procedures for energy-aware encoding.

%% file: sections/biography.tex
\begin{IEEEbiography}[{\includegraphics[width=1in,height=1.25in,clip,keepaspectratio]{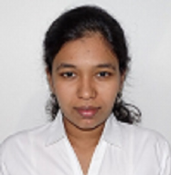}}]{Geetha Ramasubbu}(Graduate Student Member,
IEEE) received the B.E. degree in electronics and
communication engineering from Anna University,
Chennai, India, in 2015. She studied communications and multimedia engineering at Friedrich Alexander University Erlangen-Nürnberg (FAU),
Germany in 2017, and graduated with a M.Sc. degree in 2020. From 2015 to 2017, she worked as a Software Developer for Cognizant Technology Solutions, India. Since 2021, she has been a Research Scientist with the Chair of Multimedia Communications and Signal Processing, FAU. Her research interests include energy-efficient video communications and video coding.
\end{IEEEbiography}
\vspace{-2.0em}
\begin{IEEEbiography}[{\includegraphics[width=1in,height=1.25in,clip,keepaspectratio]{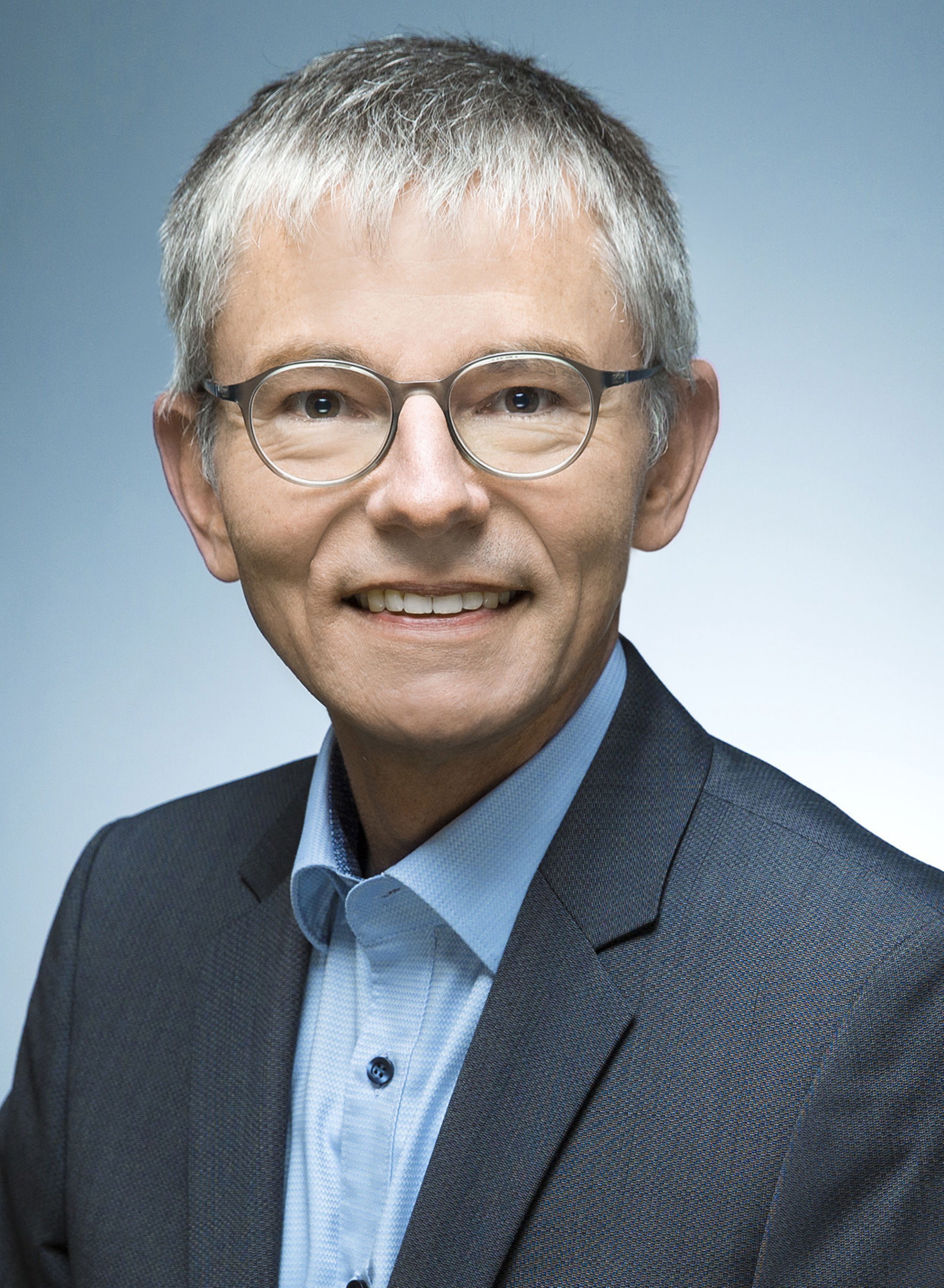}}]{Andr\'e Kaup} (Fellow, IEEE) received the Dipl.-Ing. and Dr.-Ing. degrees in electrical engineering from RWTH Aachen University, Aachen, Germany, in 1989 and 1995, respectively. He joined Siemens Corporate Technology, Munich, Germany, in 1995, and became the Head of the Mobile Applications and Services Group in 1999. Since 2001, he has been a Full Professor and the Head of the Chair of Multimedia Communications and Signal Processing at Friedrich-Alexander University Erlangen-Nürnberg (FAU), Germany. From 2005 to 2007 he was Vice Speaker of the DFG Collaborative Research Center 603. From 2015 to 2017, he served as the Head of the Department of Electrical Engineering and Vice Dean of the Faculty of Engineering at FAU. He has authored around 500 journal and conference papers and has over 120 patents granted or pending. His research interests include image and video signal processing and coding, and multimedia communication.
Dr. Kaup is vice-chair of the IEEE Image, Video, and Multidimensional Signal Processing Technical Committee and a member of the Scientific Advisory Board of the German VDE/ITG. He is an IEEE Fellow and a member of the Bavarian Academy of Sciences and Humanities, the German National Academy of Science and Engineering, and the European Academy of Sciences and Arts. He is a member of the Editorial Board of the IEEE Circuits and Systems Magazine. He was a Siemens Inventor of the Year 1998 and obtained the 1999 ITG Award. He received several IEEE best paper awards, including the Paul Dan Cristea Special Award in 2013, and his group won the Grand Video Compression Challenge from the Picture Coding Symposium 2013. The Faculty of Engineering with FAU and the State of Bavaria honored him with Teaching Awards, in 2015 and 2020, respectively. He served as an Associate Editor of the IEEE Transactions on Circuits and Systems for Video Technology. He was a Guest Editor of the IEEE Journal of Selected Topics in Signal Processing.\end{IEEEbiography}
\vspace{-2.0em}
\begin{IEEEbiography}[{\includegraphics[width=1in,height=1.25in,clip,keepaspectratio]{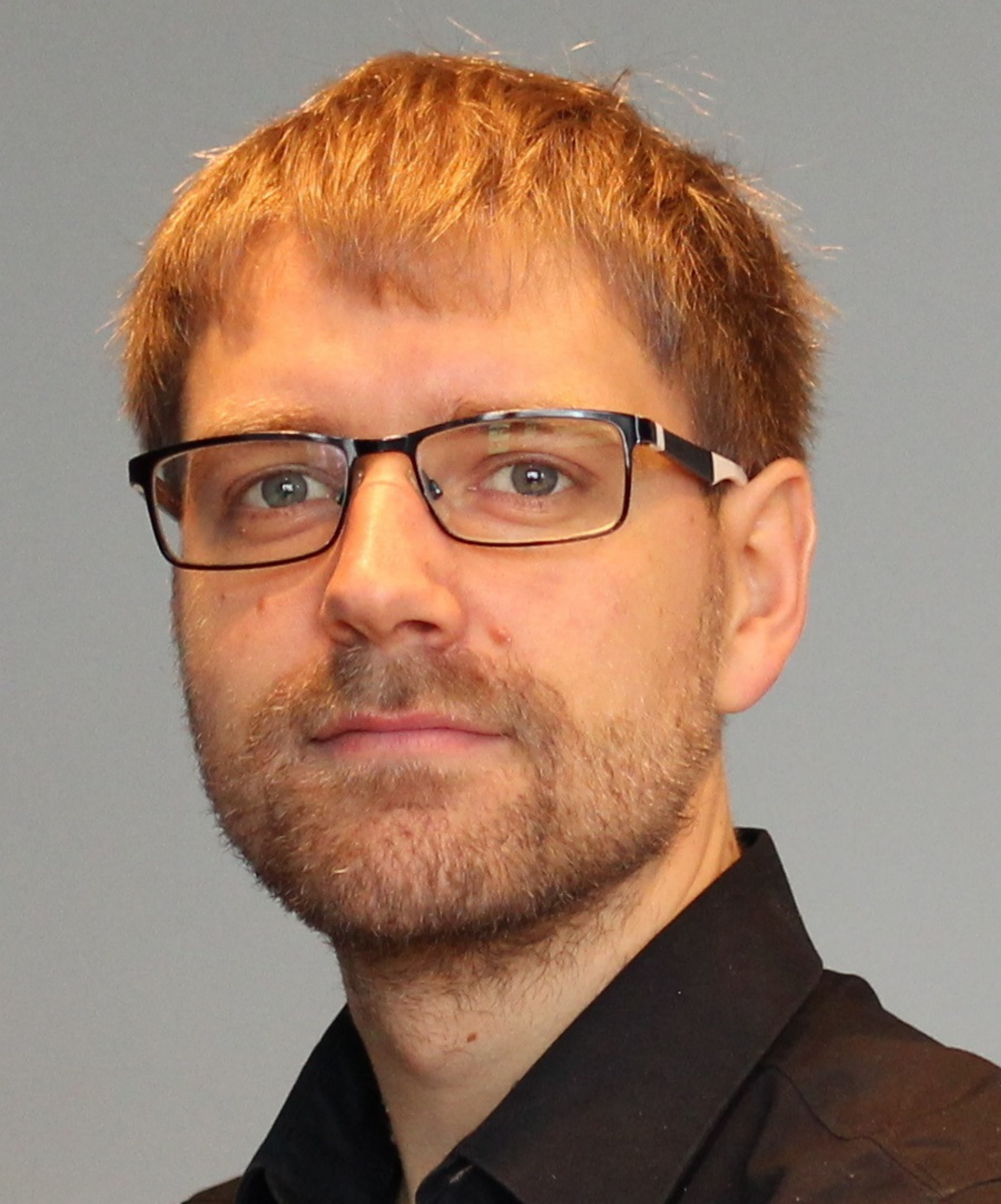}}]{Christian Herglotz} (Member, IEEE) received
the Dipl.-Ing. degree in electrical engineering
and information technology and the Dipl.-Wirt.-
Ing. degree in business administration and economics from Rheinisch-Westfälische Technische
Hochschule (RWTH) Aachen University, Germany,
in 2011 and 2012, respectively, and the Dr.-Ing.
degree from the Chair of Multimedia Communications and Signal Processing, Friedrich-Alexander Universität Erlangen-Nürnberg (FAU), Germany,
in 2017.
From 2012 to 2023, he was a Research Scientist with the Chair of
Multimedia Communications and Signal Processing, FAU. From 2018 to 2019,
he was a Postdoctoral Fellow with École de technologie supérieure in
collaboration with Summit Tech Multimedia, Montreal, Canada, on energy
efficient VR technologies. Since 2023, he has been a Substitute Professor of
computer engineering with Brandenburgische Technische Universität Cottbus Senftenberg, Germany. His current research interests include energy efficient
video communications, video coding, and efficient hardware and software
implementations for image and video processing. Since 2020, he has been
with the Visual Signal Processing and Communications Technical Committee
of the IEEE Circuits and Systems Society. From 2023-2024, he served as an Associate Editor for the IEEE Transactions on Circuits and Systems for Video Technology.
\end{IEEEbiography}